\UseRawInputEncoding

\documentclass[aip,prl,amsmath,amssymb,floatfix,reprint,citeautoscript,noeprint,superscriptaddress,twocolumn]{revtex4-2}
\usepackage{lineno}
\newcommand{\erfc}{\operatorname{erfc}}
\newcommand{\erf}{\operatorname{erf}}

\usepackage{dsfont}
\usepackage{lipsum} 
\usepackage{bibentry}
\usepackage[english]{babel}
\usepackage[dvipsnames]{xcolor}
\usepackage{graphicx}
\usepackage[caption=false]{subfig} 
\usepackage{amsmath,amssymb,bm}
\usepackage[version=3]{mhchem}
\usepackage{verbatim}
\usepackage{multirow}
\usepackage{dcolumn}
\usepackage{float}
\usepackage{nicefrac}
\usepackage{siunitx}
\usepackage{booktabs}
\usepackage{chemformula}
\usepackage{wrapfig}
\usepackage{enumitem}  
\usepackage{transparent}
\usepackage[colorlinks,allcolors=black,citecolor=blue,urlcolor=blue]{hyperref}
\usepackage{tcolorbox}
\usepackage{relsize}
\hypersetup{
    citecolor=Turquoise,
    colorlinks=true,
    linkcolor=black,    
    urlcolor=Turquoise,
    }
\usepackage{titlesec}

\usepackage{svg}

\titleformat{\section}
  {\normalfont\normalsize\bfseries} 
  {\thesection} %
  {1em} 
  {} 
  [\vspace{-5pt}] 

\newcounter{inlineletter}
\renewcommand{\theinlineletter}{\Alph{inlineletter}}
\newcommand{\inlineletterheading}[2][]{%
  \refstepcounter{inlineletter}%
  \textbf{\theinlineletter.\ #2}%
  \ifx#1\empty\else\label{#1}\fi
}
    
\DeclareSIUnit[number-unit-product = {\,}]{\amu}{amu}
\DeclareSIUnit[number-unit-product = {\,}]{\kJmol}{\kilo\joule\per\mol}
\DeclareSIUnit[number-unit-product = {\,}]{\Nsm}{\newton\second\per\meter\cubed}
\DeclareSIUnit[number-unit-product = {\,}]{\THz}{\tera\hertz}
\DeclareSIUnit[number-unit-product = {\,}]{\meV}{\milli\electronvolt}
\DeclareSIUnit[number-unit-product = {\,}]{\cal}{cal}

\newcommand{\mbf}[1]{\boldsymbol{#1}}
\newcommand{\mrm}[1]{\mathrm{#1}}

\newcommand{\tcv}[1]{\textcolor{Orchid}{#1}}
\newcommand{\etal}{\emph{et al.}}

\usepackage{libertinus}
\usepackage[justification=centerlast, labelfont={bf}]{caption}
\begin{document}

\title{Conducting electrodes in neural classical density functional theory}

\author{Dominic P. W. Thomas}
\affiliation{Department of Chemistry, Durham University, South Road,
  Durham, DH1 3LE, United Kingdom}

\author{Anna T. Bui}
\affiliation{Yusuf Hamied Department of Chemistry, University of
  Cambridge, Lensfield Road, Cambridge, CB2 1EW, United Kingdom}
\affiliation{Department of Chemistry, Stanford University, California 94305, USA}

\author{Connie J. Fairchild}
\affiliation{Yusuf Hamied Department of Chemistry, University of
  Cambridge, Lensfield Road, Cambridge, CB2 1EW, United Kingdom}

\author{Stephen J. Cox}
\email{stephen.j.cox@durham.ac.uk}
\affiliation{Department of Chemistry, Durham University, South Road,
  Durham, DH1 3LE, United Kingdom}

\date{\today}

\color{darkgray}

\begin{abstract}
  Classical density functional theory (cDFT) studies of
  electrochemical interfaces typically treat electrodes only
  implicitly, yet the microscopic nature of the electrode is known to
  affect interfacial structure and capacitance. Here, we model
  conducting electrodes explicitly within cDFT, representing them by
  the one-component plasma (OCP). Using local molecular field theory
  (LMFT) to handle long-ranged electrostatics, we train a neural
  functional for the inhomogeneous OCP in the strong-coupling
  regime. Applied to a parallel-plate capacitor, the approach recovers
  ideal-conductor behavior: the field across the gap and the
  differential capacitance agree with classical electrostatics, and
  the reversible work of charging, obtained directly from the grand
  potential, is consistent with the electrode charge. For electrodes
  with different bulk charge carrier densities, a Galvani potential
  difference arises spontaneously from both interfacial dipoles and
  charge transfer, and we determine the potential of zero charge. LMFT
  also provides a well-defined separation of the electrochemical
  potential into ``chemical'' and ``electrostatic'' contributions, and
  we show that constraints on the functional permit modeling of
    both closed- and open-circuit conditions. The framework we present
    lays a platform for studying how electrode properties affect
  electric double layers and blue-energy cycles.
\end{abstract}

\maketitle

\section{Introduction}

The defining property of an electrode is that the electrochemical
potential can be held constant relative to a well-defined
reference. This ability to maintain a prescribed potential enables
controlled charge transfer and, consequently, the performance of
useful electrical work. In a closed circuit comprising two electrodes,
the resulting response of the electrode charge $Q$ to an imposed
potential difference $\Psi$ is characterized by the differential
capacitance
\begin{equation}
  \label{eqn:Cdiff-def}
  C_{\rm diff} = \bigg(\frac{\partial Q}{\partial\Psi}\bigg)_T.
\end{equation}
The differential capacitance depends sensitively on the medium
separating the electrodes. For example, in the standard textbook view
\cite{mills_quantities_1993} of a parallel-plate capacitor comprising
two perfectly conducting electrodes of cross-sectional area $A$, whose
surfaces are separated by a dielectric medium of thickness $d$,
\begin{equation}
  \label{eq:IdealCapacitor}
  C_{\rm diff} = \frac{A\epsilon}{4\pi d},
\end{equation}
where $\epsilon$ is the relative permittivity of the medium between
the electrodes. (Throughout this work, we adopt a Gaussian unit system
of electrostatics.) When an electrolyte solution is placed in the gap,
the formation of electric double layers (EDLs) at the electrode
surfaces not only influences, but ultimately dominates the mechanism of
energy storage. Consequently, considerable experimental and theoretical 
research effort has focused on understanding how microscopic properties
of the liquid control charge and energy storage at electrode interfaces 
\cite{salanne_efficient_2016,
  griffin_situ_2015, chmiola_anomalous_2006, cats_differential_2021,
  tan_nanoconfined_2022}.

From a theoretical perspective, traditional approaches rooted in
Poisson--Boltzmann theory have proven highly successful. However, they
become increasingly inadequate at high ionic strengths and when the
characteristic geometric length scales of the system approach
molecular correlation lengths. In the context of electrical energy
storage, supercapacitors comprising nanoporous carbon electrodes
provide a particularly important example \cite{salanne_efficient_2016, forse_new_2016, simon_perspectives_2020, merlet_molecular_2012, fong_physical_2025}, where
characteristic pore dimensions frequently become comparable to
molecular length scales, and may be substantially smaller than
screening lengths predicted by Debye--H\"uckel theory.

Molecular simulations have proven transformative in moving beyond
Poisson--Boltzmann descriptions of charged liquid--solid interfaces
\cite{fedorov_towards_2008, scalfi_molecular_2021,
  merlet_electric_2014, asta_lattice_2019, simoncelli_blue_2018,
  grisafi_accelerating_2024}.  Central to this progress has been the
development of molecular dynamics methods in which electrode
potentials, rather than electrode charges, are held fixed. First
  proposed by Siepmann and Sprik \cite{siepmann_influence_1995} and
  subsequently extended to electrochemical cells by Reed \textit{et
    al.}  \cite{reed_electrochemical_2007}, these constant-potential
  methods represent metallic surfaces by classical Gaussian charge
  distributions whose amplitudes fluctuate so as to satisfy
  electroneutrality and a prescribed potential difference between the
  electrodes. Such constant-potential methods are now widely employed
  in simulations of electrochemical interfaces
  \cite{kattirtzi_microscopic_2017, marin-lafleche_metalwalls_2020,ahrens-iwers_electrode_2022,
    serva_effect_2021, scalfi_microscopic_2021,
    pireddu_impedance_2024}. 

Underpinning the ability of molecular simulations to go beyond
Poisson--Boltzmann approaches is that they resolve the system at the
level of individually interacting atoms and molecules.  However, a
significant computational cost comes from the fact that any molecular
dynamics scheme attempts to sample the phase space probability
distribution at the many-body level; to obtain any statistically
meaningful quantities, averages must be taken over many microscopic
configurations. In contrast, classical density functional theory
(cDFT) provides a rigorous framework in which only average one-body
densities need to be resolved to understand the equilibrium structure
and thermodynamics of fluids \cite{evans_nature_1979}. While in
principle exact, practical application of cDFT has been limited by the
need to use approximate forms of the free energy functional. Recently,
the use of neural networks to accurately represent free energy
functionals has shown great promise \cite{Sammuller2023, dijkman_learning_2025}.  In
particular, for systems with short-ranged interactions, the neural
cDFT approach of Samm\"{u}ller \etal \cite{Sammuller2023} has
been successfully applied to many different fluids, including
  hard spheres, (multicomponent) Lennard-Jones fluids
  \cite{Sammuller2025,robitschko_learning_2025, zhou_roles_nodate,
    bui_unified_2026}, and carbon dioxide \cite{yang_high-dimensional_2025}. 
Beyond simple pairwise interactions, neural cDFT has also been used 
with machine-learned interatomic potentials \cite{bui_unified_2026}.

For fluids with the long-ranged electrostatic interactions relevant to
electrochemical systems, Bui and Cox \cite{Bui2025prl} demonstrated
that neural cDFT can be combined with local molecular field theory
(LMFT) \cite{chen_local_2006, weeks_roles_1998, rodgers_local_2008, rodgers_attraction_2006, remsing_long-ranged_2016, cox_dielectric_2020} 
to describe both primitive
electrolytes and polar molecular fluids such as water
\cite{bui2025dielectro, bui_first_2025}. A predictive theory of
electrochemical interfaces requires more than just an accurate
description of the fluid, however. Even in non-Faradaic cells, the
microscopic properties of the electrodes themselves can substantially
affect the structure and thermodynamics of the interface. For example,
electrode metallicity has been found to influence the freezing of
ionic liquids \cite{comtet_nanoscale_2017}, while accounting for
finite Thomas--Fermi screening in constant potential simulations
affects microscopic structure, capacitance, and wetting properties
\cite{scalfi_semiclassical_2020, scalfi_microscopic_2021,
  serva_effect_2021}. Recent experimental studies have also found the
microscopic structure of nanoporous carbon electrodes to be important,
with smaller graphene-like domains and increased disorder being linked
to enhanced capacitance \cite{liu_structural_2024}.

While previous cDFT studies have modeled electrochemical cells, their
focus has remained on the fluid, with the effect of the electrodes
only entering implicitly \cite{cats_capacitance_2022,
  cats_differential_2021}.  Here, we adopt a different perspective in
which we model electrodes explicitly within the cDFT framework, albeit
as classical objects. While treating the electrodes as classical
fluids is a drastic approximation, we are motivated by the success of
constant potential simulations in which the charge distribution
  is also treated classically.  \cite{scalfi_molecular_2021,
  scalfi_microscopic_2021, jeanmairet_microscopic_2022,
  cats_capacitance_2022, son_image-charge_2021}.  Beyond just a
methodological development, however, we also argue that the LMFT
approach to cDFT provides a natural conceptual framework to describe
electrochemical systems. In particular, the notion of the
electrochemical potential comprising a local ``chemical'' component
and long-ranged ``electrostatic'' component emerges naturally; while
this splitting ultimately remains arbitrary, in the LMFT framework it
can be understood as arising from a well-controlled mean-field
approximation.

The remainder of the article is organized as follows. In
Sec.~\ref{sec:theory} we provide a brief overview of neural cDFT and
LMFT. In Sec.~\ref{sec:inhomOCP}, we introduce the one-component
plasma (OCP) as the microscopic model that we will use to explicitly
describe electrodes. In Sec.~\ref{sec:electrochemPsi} we show how
well-defined ``chemical'' and ``electrostatic'' contributions to the
electrochemical potential emerge within the LMFT framework. Using
these insights, we then build a simple parallel-plate capacitor with
neural cDFT and explore its thermodynamics in
Sec.~\ref{sec:capacitor}, where we also discuss the role of
constraints in modeling electrical circuits. We end with a summary and
outlook in Sec.~\ref{sec:conclusion}.

\section{Brief overview of neural cDFT and LMFT}
\label{sec:theory}

In this section, we provide a brief overview of cDFT and LMFT,
along with introducing key ideas from neural cDFT. For the purposes of
this work, we restrict our discussion to primitive electrolyte
models, where the equilibrium charge density is a simple weighted sum
of the set of equilibrium one-body densities, $\{ \rho_\alpha \}$,
\begin{equation}
  n(\mbf{r}) = \sum_\alpha q_\alpha \rho_\alpha (\mbf{r}),
\end{equation}
where $q_\alpha$ is the charge of a species $\alpha$. We stress,
  however, that the following discussion generalizes to non-primitive
  electrolyte models, such as molecular polar fluids
\cite{bui_first_2025, bui2025dielectro}.

The central object of cDFT is the grand potential functional
\cite{evans_nature_1979, hansen_theory_2013},
\begin{multline}\label{eq:GrandPotential}
  \varOmega_V [\{ \varrho_\alpha \}] = \mathcal{F}^{(\mrm{id})}_\mrm{intr}[\{ \varrho_\alpha \}] + \mathcal{F}^{(\mrm{ex})}_\mrm{intr}[\{ \varrho_\alpha \}] \\ + \sum_\alpha \int \mrm{d}\mbf{r} \varrho_\alpha(\mbf{r}) \left( V_\mrm{ext,\alpha}(\mbf{r}) + q_\alpha \phi(\mbf{r}) - \mu_\alpha \right), 
\end{multline}
where $\{ \varrho_\alpha \}$ is the set of average, but not
necessarily equilibrium, one-body densities of the fluid. The ideal
and excess Helmholtz free energy functionals,
$\mathcal{F}^{(\mrm{id})}_\mrm{intr}$ and
$\mathcal{F}^{(\mrm{ex})}_\mrm{intr}$ respectively, depend on neither
the non-electrostatic external potentials
$\{ V_{\mrm{ext},\alpha} \}$, external electrostatic potential
$\phi$, nor the chemical potentials $\{ \mu_{\alpha} \}$. The
  equilibrium densities minimize $\varOmega_V$ and satisfy the set of
  coupled Euler--Lagrange equations,
\begin{equation}
  \label{eq:EL}
  \rho_\alpha(\mbf{r}) = 
             \Lambda^{-3}_\alpha \mathrm{e}^{- \beta[V_{\mrm{ext},\alpha}(\mbf{r}) + q_\alpha \phi(\mbf{r}) - \mu_\alpha] + c^{(1)}_\alpha(\mbf{r};[\{\rho_\alpha\}])}
\end{equation}
where $\beta = 1/k_\mrm{B}T$ ($T$ is the temperature and $k_\mrm{B}$
is the Boltzmann constant) and $\Lambda_\alpha$ is the thermal de
Broglie wavelength of species $\alpha$. The one-body direct
correlation functional of species $\alpha$,
\begin{equation}
  c_\alpha^{(1)}(\boldsymbol{r};[\{\varrho_\alpha\}]) = -\frac{\delta\beta \mathcal{F}_{\rm intr}^{\rm (ex)}[\{\varrho_\alpha\}]}{\delta\varrho_\alpha(\boldsymbol{r})}
\end{equation}
acts as a self-consistent potential that encodes the effects of
microscopic correlations.

While the ideal contribution is known exactly,
\begin{equation}
  \mathcal{F}_{\rm intr}^{\rm (id)}[\{\varrho_\alpha\}] = k_{\rm B}T\sum_\alpha \int\!\mathrm{d}\boldsymbol{r}\,\varrho_\alpha(\boldsymbol{r})\big[\ln\big(\Lambda_\alpha^3\varrho_\alpha(\boldsymbol{r})\big)-1\big],
\end{equation}
in general $\mathcal{F}_\mrm{intr}^{(\mrm{ex})}$ is not; practical use
of cDFT therefore hinges upon the availability of suitable
approximations. For hard sphere fluids, well-established functionals
based on Rosenfeld's fundamental measure theory have been shown to be
highly accurate \cite{rosenfeld_free-energy_1989,
  roth_fundamental_2002, roth_fundamental_2010,
  hansen-goos_density_2006}. When combined with mean-field treatments
of attractive interactions, these hard sphere functionals have
provided key insights into the physical behaviour of fluids
\cite{archer_relationship_2013, evans_drying_2017,
  janek_uniform_2026}. While electrostatic interactions can also be
treated in a mean-field fashion, doing so can lead to issues
surrounding thermodynamic consistency, and contributions beyond
mean-field are known to be significant \cite{cats_capacitance_2022,
  cats_differential_2021, bruch_incorporating_2024, roth_shells_2016}.

Neural cDFT is a recently proposed approach that is showing great
  promise for going beyond hard spheres. The underlying premise of
neural cDFT is simple; by obtaining $\{\rho_\alpha\}$ from many grand
canonical Monte Carlo simulations with known
$\{V_{{\rm ext},\alpha}\}$, $\phi$, and $\{\mu_\alpha\}$, and
rearranging the Euler\tcv{--}Lagrange equation (Eq.~\ref{eq:EL}),
\begin{equation*}
  c_\alpha^{(1)}(\boldsymbol{r};[\{\rho_\alpha\}]) =  \ln\big(\Lambda_\alpha^3\rho_\alpha(\boldsymbol{r})\big) + \beta\big(V_{{\rm ext},\alpha}(\boldsymbol{r})+q_\alpha\phi(\boldsymbol{r})-\mu_\alpha\big),
\end{equation*}
a training set can be established for a neural network to learn the
functional relationship between $c_\alpha^{(1)}$ and a local window of
$\{\rho_\alpha\}$. We refer the reader to the original work by
Samm\"uller \emph{et al.} \cite{Sammuller2023} for a more detailed
discussion (see also Sec. \ref{sec:methods}).  Early neural cDFT
studies have focused on planar inhomogeneous geometries (i.e.,
  $\rho_\alpha(\boldsymbol{r})\to \rho_\alpha(z)$), though we note
recent work extending the approach to spherical geometry \cite{kampa_spherical_2026} 
as well as studies
resolving inhomogeneities in multiple spatial dimensions
\cite{cheng_equivariant_2026, glitsch_neural_2025,
  lyu_structure-preserving_2026, weimar_cubic-equivariant_2026,
  bitzer2026neuraldensityfunctionalspatial,
  bui2026characterizingadsorptionthermodynamicscarbon}.

\begin{figure}[!t]
  \centering
  \includegraphics[width=8.5cm]{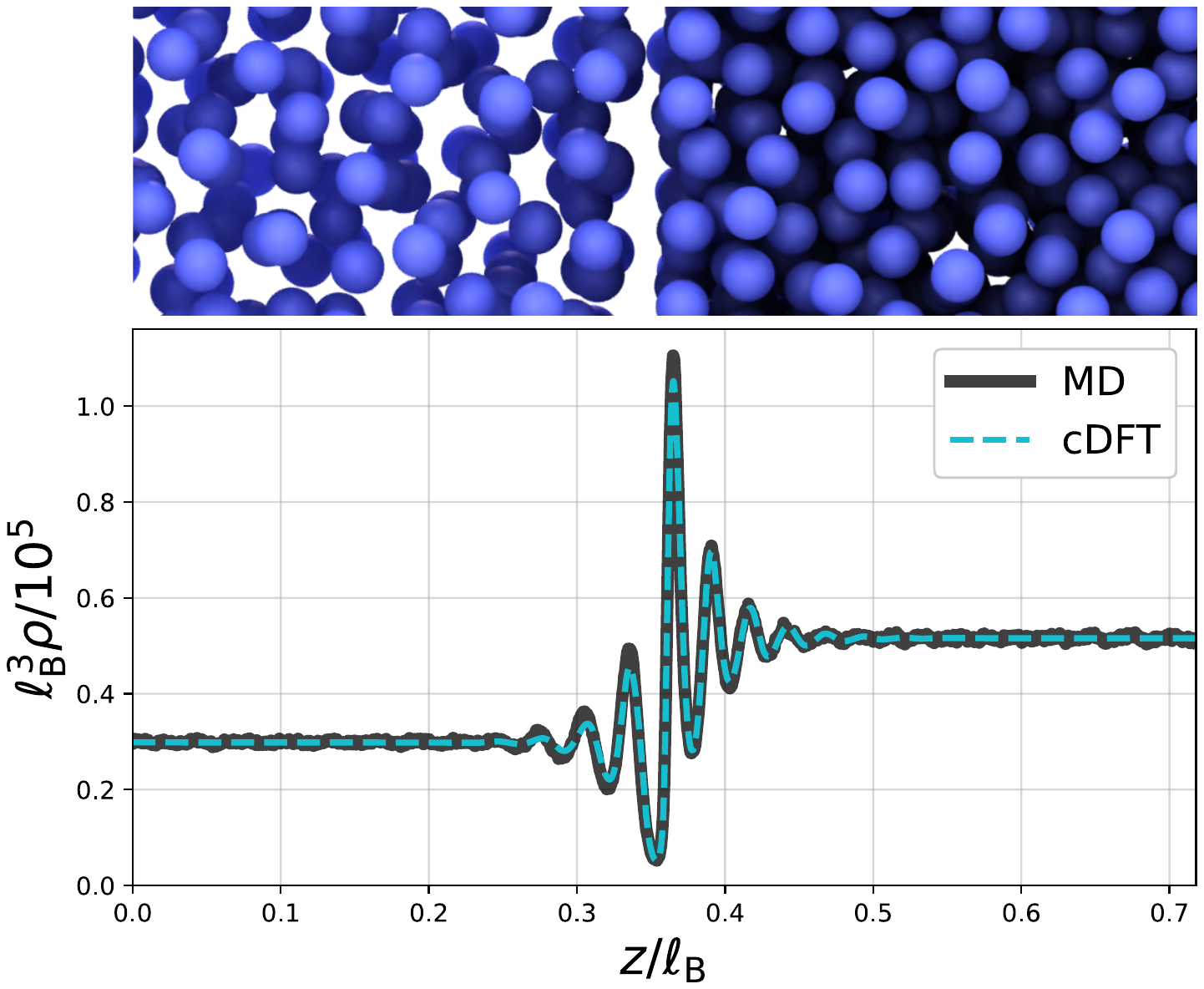}
  \caption{\textbf{Neural cDFT with LMFT accurately describes the
      structure of the inhomogeneous OCP.} Top: MD simulation snapshot
    of an OCP junction between two different background charge
    densities ($\Gamma_{\rm A} = 60$ and $\Gamma_{\rm B} = 50$, see
    Sec.~\ref{sec:inhomOCP}). Only part of the simulation cell is
    shown. Bottom: Corresponding density profiles obtained with MD
    (solid) and neural cDFT with LMFT (dashes).}
    \label{fig:cdft-sim}
\end{figure}

However, for systems with long-ranged electrostatic interactions,
neural cDFT's underpinning assumption---that $c^{(1)}_\alpha$ only
depends on a local density window---fails. Combining LMFT with neural
cDFT provides a robust strategy to overcome this obstacle posed by
long-ranged interactions \cite{rodgers_local_2008,
  archer_relationship_2013, Bui2025prl, bui_first_2025}. In LMFT, the
Coulomb potential is exactly separated into short- and long-ranged
contributions,
\begin{equation}
  \label{eq:LMFT-splitting}
  \frac{1}{r} = \underbrace{\frac{\erfc(\kappa r)}{r}}_{v_0(r)} + \underbrace{\frac{\erf(\kappa r)}{r}}_{v_1(r)}.
\end{equation}
A short-ranged reference system is then constructed by neglecting
$v_1$, i.e., Coulomb interactions are replaced by $v_0$. Denoting this
reference system with the subscript ``R'', LMFT asserts that there
exists a one-body external potential, $\phi_{\rm R}$, such that its
one-body densities match those of the fully interacting system:
\begin{equation}
  \label{eqn:lmft-condition}
  \rho_{\mrm{\alpha,\mrm{R}}}(\mbf{r};\phi_\mrm{R}) = \rho_{\mrm{\alpha}}(\mbf{r};\phi).
\end{equation}
For primitive models, Eq.~\ref{eqn:lmft-condition} also implies
  that $n_{\rm R} = n$.

Provided that $\phi_{\rm R}$ exists, the one-body direct
correlation functionals can be written exactly as
\cite{archer_relationship_2013}
\begin{equation}
  \label{eq:c1neural}
  c^{(1)}_\alpha (\mbf{r};[\{ \rho_\alpha \}]) = c^{(1)}_\mrm{\alpha,R} (\mbf{r};[\{ \rho_\alpha \}]) -\beta \Delta \mu_\alpha + \beta q_\alpha \Delta \phi(\mbf{r}),
\end{equation}
where $\Delta\phi = \phi-\phi_{\rm R}$, and
  $\Delta\mu_\alpha = \mu_\alpha - \mu_{\alpha,\rm R}$ is the
  difference in chemical potentials between the full and reference
  systems, evaluated at the same density.
Weeks and co-workers \cite{rodgers_local_2008, chen_local_2006, rodgers_interplay_2008, rodgers_attraction_2006} have demonstrated that, provided $\kappa^{-1}$ is
sufficiently large, the mean-field form,
\begin{equation}
  \label{eq:restructuring}
  \Delta \phi(\mbf{r}) = - \int \mrm{d}\mbf{r^\prime} n(\mbf{r^\prime}) v_1 (|\mbf{r} - \mbf{r^\prime}|),
\end{equation}
is an excellent approximation of the restructuring potential.
The chemical potential correction, $\Delta \mu_\alpha$, is system
dependent, and for primitive electrolyte models
\begin{equation}
  \label{eq:deltaMu}
    \Delta \mu_\alpha = - \frac{q^2_\alpha}{\kappa^{-1}\sqrt{\pi}}
\end{equation}
has been shown to be highly accurate \cite{Bui2025prl}.

Despite LMFT's simple mean-field form, we stress that it is not an
\textit{ad hoc} mean-field theory; $\kappa^{-1}$ is chosen such that
the reference system accurately captures the system's local
correlations. We refer the reader to the original works by Weeks and
co-workers~\cite{rodgers_local_2008, chen_local_2006,
  rodgers_interplay_2008, rodgers_attraction_2006}, along with recent
developments deriving LMFT in the context of hyperdensity functional
theory \cite{bui_first_2025}. By explicitly simulating the reference
system in which Coulomb interactions are replaced by $v_0$, neural
cDFT can then be used to accurately determine
$c^{(1)}_{\alpha,\rm R}$. Equations \ref{eq:c1neural},
\ref{eq:restructuring} and \ref{eq:deltaMu} then define a cDFT of the
long-ranged system.  We refer the reader to
Refs.~\onlinecite{Bui2025prl,bui2025dielectro,
  bui_first_2025,zhou_roles_nodate} for recent applications of this
LMFT approach to neural cDFT \cite{bui_molecular_2026}. 

In this paper, we will use neural cDFT to describe the
  inhomogeneous OCP, which we detail in Sec.~\ref{sec:inhomOCP}. In
  Fig.~\ref{fig:cdft-sim} we compare the structure of the
  inhomogeneous OCP predicted by neural cDFT to that obtained directly
  from a molecular dynamics (MD) simulation. Despite some small
  discrepancies in peak heights, overall agreement between the cDFT
  and MD simulation is excellent.

\begin{figure*}[!t]
    \centering
    \includegraphics[width=17cm]{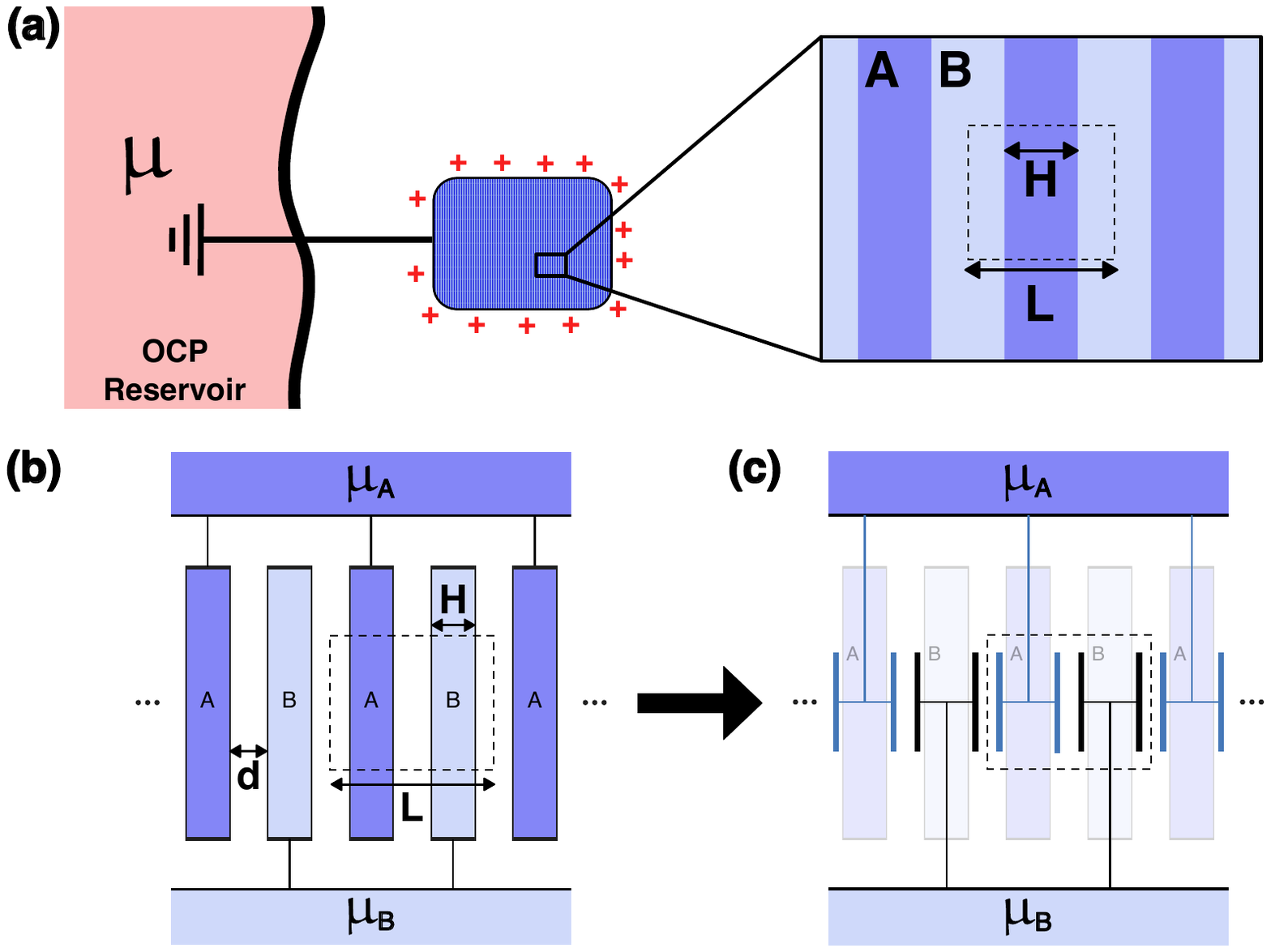}
    \caption{\textbf{Modeling conducting bodies in the grand canonical
        ensemble with the OCP.} (a) A finite conducting body of OCP in
      chemical equilibrium with a reservoir. The chemical potential
      $\mu$ only influences the surface charge on the finite body. If
      the interior structure comprises alternating layers of
      background charge density, denoted ``A'' and ``B'', then the
      average OCP particle density is nonuniform, though over a period
      $L$ (black dashed box), the system is electroneutral. The
      electrochemical potential associated with bulk electroneutrality
      is denoted $\bar{\mu}$. (b) Parallel-plate capacitors under
      periodic boundary conditions can be considered as introducing a
      vacuum gap of thickness $d$ between A and B, and coupling each
      to its own reservoir with $\mu_{\rm A} = \bar{\mu} - q\Psi/2$
      and $\mu_{\rm B} = \bar{\mu} + q\Psi/2$, respectively, where
      $\Psi$ is the electrochemical bias. (c) Equivalent circuit model
      of the OCP capacitor system. Each OCP--vacuum interface
      acts as a capacitor plate, forming an array of capacitors of
      alternating orientation connected in parallel.}
    \label{fig:cDFTschematic}
\end{figure*}

\section[]{The inhomogeneous one-component plasma}\label{sec:inhomOCP}

The first step toward achieving our goal of describing conducting
electrodes explicitly within the cDFT framework is to identify an
appropriate microscopic model. To this end, we turn our attention
towards the classical analogue of the quantum jellium model: the
one-component plasma (OCP). The OCP comprises like-charged particles
that \emph{only} interact via the Coulomb potential, along with a
compensating background charge. That is, for $N$ particles in a volume
$V$, with an average uniform density, $\bar{\rho} = N/V$, the
instantaneous charge density is
\begin{equation}
  \hat{n}(\mbf{r}) = q \left[ \sum_i \delta(\mbf{r} - \mbf{r_i}) - \frac{N}{V} \right],
\end{equation}
where $\mbf{r_i}$ is the position of a particle $i$, and $q$ is the
charge on the particles. Under periodic boundary conditions, the
potential energy may be formally expressed as
\begin{equation}
  \hat{U}(\mbf{r}^N) = \frac{1}{2V} \sum_{\mbf{k}\neq \mathbf{0}} \frac{4 \pi}{k^2} |\hat{n}_{\mbf{k}}|^2, 
\end{equation}
where the sum runs over all non-zero reciprocal lattice vectors
  $\mbf{k}$, and
\begin{equation}
  \hat{n}_{\mbf{k}} = \int_V \mrm{d}\mbf{r}\,n(\mbf{r}) \exp(-i \mbf{k} \cdot \mbf{r}).
\end{equation}

Unlike other fluids, the OCP possesses no intrinsic microscopic length
scale associated with its interaction potential. Instead, the
thermodynamic state is completely determined by the ratio of the
(valency-scaled) Bjerrum length, $\ell_{\rm B} = \beta q^2$, and the
Wigner--Seitz radius $a = (3/4\pi\bar{\rho})^{1/3}$:
\begin{equation}
  \Gamma = \ell_{\rm B}/a.
\end{equation}
For our purposes, and consistent with the cDFT framework, it is
  convenient to fix $\ell_{\rm B}$ by holding $q$ and $T$ constant.

Due to its status as the prototypical model of a Coulomb fluid,
  with applications ranging from astrophysics and warm dense matter,
  to colloidal suspensions and electrolytes, the OCP has been widely
  studied \cite{ichimaru_strongly_1982, Donko2002,
    tamashiro_one-component_1999, Baus1980}. For $\Gamma \ll 1$, the average
  Coulomb interaction energy is small compared to $k_{\rm B}T$
  resulting in a gas-like, weakly correlated fluid. In this
  weak-coupling regime, Debye--H\"uckel theory provides a reasonable
  description. In contrast, for $\Gamma > 1$, average Coulomb
  interactions exceed the thermal energy, resulting in a strongly
  correlated fluid.\footnote{At $\Gamma \simeq 175$ the OCP undergoes
    a transition to a Wigner crystal phase that we do not consider in
    this article.}  For the uniform OCP, traditional liquid-state
  theories reasonably describe correlations in both the weak- and
  strong-coupling regimes \cite{Brush1966, Hansen1973, rosenfeld_high-density_1986, leote_de_carvalho_decay_1999, rosenfeld_semi-analytic_1980}. 

  For the purpose of modelling conducting walls, however, we require
  an accurate theoretical description of the inhomogeneous OCP. While
  a number of theoretical approaches have been proposed
  \cite{Badiali1982, schmickler_interphase_1984, ballone_surface_1981,
    ballone_surface_1983, evans_density_1980}, their quantitative
  accuracy and numerical convenience at strong coupling remain less
  well established than for the uniform fluid. In the following, we
  will use neural cDFT to describe the inhomogeneous OCP. We focus on
  thermodynamic states in the strong-coupling regime,
  $45 \leq \Gamma \leq 75$, which are challenging for conventional
    liquid-state theories \cite{Lucco2022, levesque_surface_1983, shaffer_pair_2017}. 

As the OCP comprises a single species, the grand potential functional
adopts a simpler form than for a multicomponent system,
\begin{equation}
  \label{eq:OCPgrandpot}
  \begin{split}
    \varOmega_{\rm{V}} [ \varrho ] = \,&\, \mathcal{F}^{(\mrm{id})}_\mrm{intr}[ \varrho ] + \mathcal{F}^{(\mrm{ex})}_\mrm{intr}[ \varrho ] \\
    &+ \int \! \mrm{d}\mbf{r} \varrho(\mbf{r}) \big( V_\mrm{ext}(\mbf{r}) + q \phi(\mbf{r}) - \mu \big) \\ & + \int \! \mrm{d}\mbf{r} \, n_\mathrm{ext}(\mathbf{r}) \phi(\mbf{r}),   
  \end{split}
\end{equation}
where the final term describes the interaction of an external charge distribution with the external electrostatic potential, and we have dropped the redundant species label. Despite this
apparent simplification, interpreting the OCP in the grand canonical
ensemble is more nuanced than for a typical fluid. For example,
consider the system depicted schematically in
Fig.~\ref{fig:cDFTschematic}(a), in which a finite volume $V$ of OCP
is connected to an OCP reservoir with chemical potential $\mu$. We
assume the reservoir is sufficiently large that it acts as an
electrical ground that can freely exchange charge (i.e., it has
infinite capacitance). Because the OCP is a conductor, any excess
charge is confined to the surface region. Since the OCP particles
themselves are the sole charge carriers, exchanging particles with the
reservoir alters only the surface charge, while interior properties of
the finite OCP volume remain independent of the reservoir chemical
potential \cite{jancovici_charge_2003,
  van_beijeren_thermodynamics_1979, lieb_constitution_1972}.

As a platform to investigate a two-electrode electrochemical cell, we
consider a scenario in which the interior of the volume comprises
alternating regions of otherwise uniform background charge, rather
than a simple constant background charge
[Fig.~\ref{fig:cDFTschematic}(a)].  We refer to the alternating
regions as ``A'' and ``B.''  Such a layered material supports a
nonuniform density of OCP particles. In practice, we do not consider
the finite system as depicted in
Fig.~\ref{fig:cDFTschematic}(a). Rather, we aim to establish the
nonuniform particle density by treating the interior of the volume
under periodic boundary conditions, with the inhomogeneous background
charge acting as an external charge density,
\begin{equation}
  \label{eq:periodic-system}
  n_\mrm{ext}(z) = \sum_{m=-\infty}^\infty n^{(0)}_{\mrm{ext}} (z + mL),
\end{equation}
that exerts an electrostatic potential on the OCP particles. We
  denote the contribution to $\phi$ arising from $n_\mrm{ext}$ as
  $\phi_\mrm{ext}$. Here, we have defined the $z$ direction to be
orthogonal to the plane of the layers, and $n_{\rm ext}^{(0)}$ is the
external charge distribution in the primary cell,
\begin{equation}
  \label{eqn:next_contact2}
  n^{(0)}_{\rm ext}(z) = 
  \begin{cases}
    n_\mathrm{A} & (0 \leq z < H), \\
    n_\mathrm{B} & (H \leq z < L), \\
    0 & \mrm{(otherwise),}      
  \end{cases}
\end{equation}
defined on the interval $0 \le z < L$ and extended periodically
according to Eq.~\eqref{eq:periodic-system}. In
  Eq.~\ref{eqn:next_contact2}, $n_{\rm A}$ and $n_{\rm B}$ are the
background charge densities in A and B, respectively, and $H$ is the
thickness of A.

While the layered structure of the background charge will result in
nontrivial inhomogeneities in $\rho$, over a period the system
nonetheless remains electroneutral,
\begin{equation}
  \label{eq:period-neutral}
  \int_0^L\!\mathrm{d}z\,\big[n_{\rm ext}(z)/q + \rho(z)\big] = 0.
\end{equation}
In the context of cDFT, we enforce Eq. \ref{eq:period-neutral} by
  introducing a constrained functional
\begin{equation}
  \label{eq:constrainedMin}
  \tilde\varOmega_V([\varrho],\mu^\ast) = \varOmega_V[\varrho] - \mu^\ast\int_0^L\!\mathrm{d}z\,\big[ n_{\rm ext}(z)/q + \varrho(z)\big],
\end{equation}
where $\mu^\ast$ is the Lagrange multiplier that enforces
electroneutrality. The equilibrium density and $\mu^\ast$ follow from
the usual stationarity conditions
$\delta\tilde\varOmega_V/\delta\varrho(z)=0$ and
$\partial\tilde\varOmega_V/\partial\mu^\ast=0$. Together with
Eq. \ref{eq:OCPgrandpot}, Eq. \ref{eq:constrainedMin} makes explicit
that $\mu$ does not influence the interior properties of the
conducting material; upon changing the reservoir chemical potential,
the equilibrium value of the Lagrange multiplier $\mu^\ast$ varies to
maintain a constant electrochemical potential
$\bar{\mu} = \mu + \mu^\ast$ consistent with bulk electroneutrality.

\section[]{Electrochemical potentials and LMFT}\label{sec:electrochemPsi}
\label{sec:Electrochemical}

Gradients in electrochemical potential drive the transport of charged
particles. It is common to interpret this driving force as arising
from distinct chemical and electrostatic contributions
\cite{newman_electrochemical_2012,
  boettcher_potentially_2021}. Thermodynamically, such a partitioning
is not uniquely defined for individual ionic species
\cite{Guggenheim1929}.  Yet at equilibrium, the Nernst equation, which
follows from the uniformity of the electrochemical potential of each
species, is independent of how the partition is made. Although
the arbitrariness of such a splitting cannot be removed, in this
section we show that within the LMFT framework, well-defined
``chemical'' and ``electrostatic'' contributions to $\bar{\mu}$ can be
identified, in a way that remains directly connected to the underlying
microscopic partition function.

\begin{figure}[!t]
  \centering
  \includegraphics[width=8.5cm]{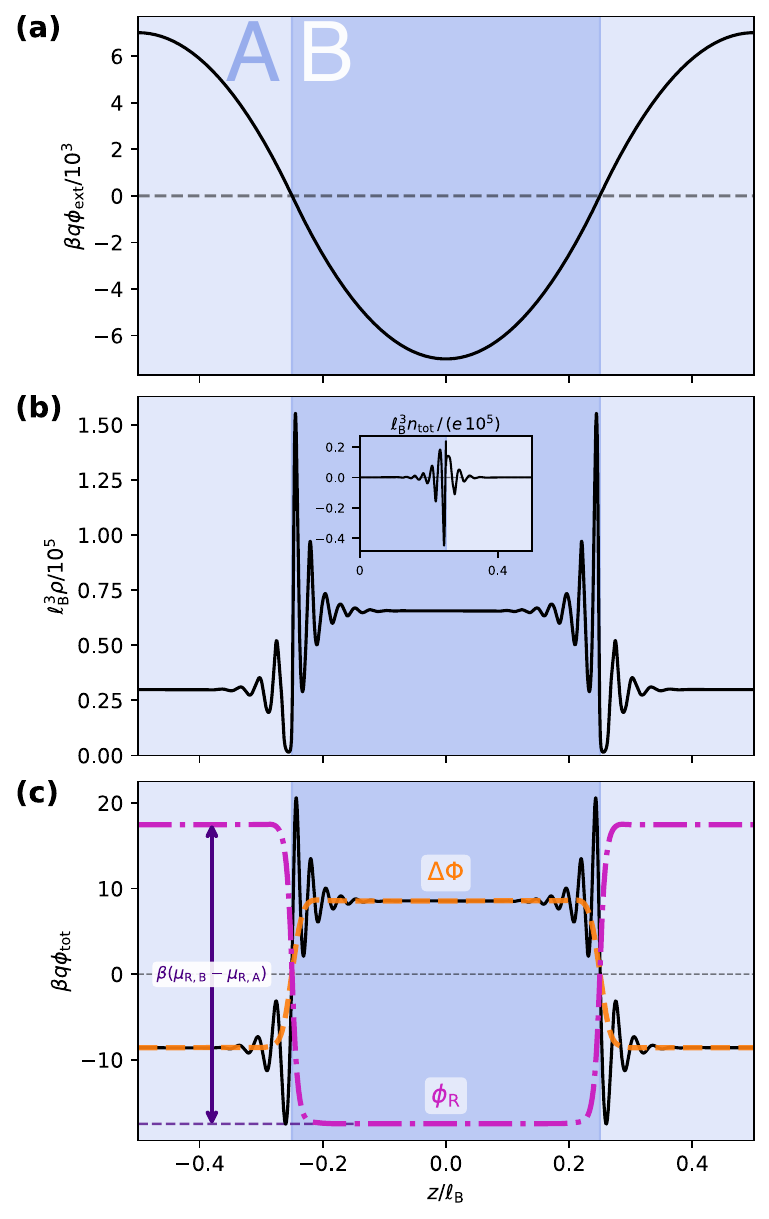}
  \caption{\textbf{OCP structure and potential differences across
      alternating layers of background charge predicted by neural
      cDFT.} (a) The external electrostatic potential generated by the
    inhomogeneous background charge density with
    $\Gamma_{\rm A} = 50.0$ and $\Gamma_{\rm B} = 65.0$ (see
    Eq.~\ref{eqn:next_contact2}); note that it does not reach
    well-defined plateau values away from the interfaces. (b)
    $\rho(z)$ obtained from neural cDFT. For these relatively high
    values of $\Gamma$, pronounced structure is observed at the
    interfaces. Nonzero total charge density is only observed at the
    interfaces, as shown in the inset. (c) The total
      electrostatic potential $\phi_{\rm tot}$ exhibits a difference
      between A and B, and fine structure at the interfaces. While
    the restructured potential $\phi_{\rm R}$ is determined by the
    difference in chemical potentials in the short-ranged reference
    system (Eq.~\ref{eq:electroEquil}), only its long-range component
    $\Delta\Phi$ determines the Galvani potential difference between A
    and B (Eq.~\ref{eq:phiAB}).}
  \label{fig:LMFT_potentials}
\end{figure}

We again consider the inhomogeneous system discussed in
Sec.~\ref{sec:inhomOCP}, with $n_{\rm A}$ and $n_{\rm B}$ chosen to
correspond to $\Gamma_{\rm A} = 50$ and $\Gamma_{\rm B} = 65$,
respectively, and $H = L/2 = 0.5\ell_{\rm B}$. The external potential
generated by this charge distribution is shown in
Fig.~\ref{fig:LMFT_potentials}(a). Within the LMFT framework, the
equilibrium one-body density satisfies the Euler--Lagrange equation
that results from the constrained minimization
(Eq.~\ref{eq:constrainedMin})
\begin{equation}
  \ln \left( \Lambda^3 \rho(z) \right) = c^{(1)}_\mrm{R} (z;[\rho]) - \beta q \phi_\mrm{R}(z) + \beta \bar\mu_\mrm{R}.
\end{equation}
As seen in Fig.~\ref{fig:LMFT_potentials}(b), far from the interfaces
$\rho$ acts to neutralize the background charge, i.e.,
$q\rho(z_{\rm A}) = q\bar{\rho}_{\rm A} = -n_{\rm A}$, and
$q\rho(z_{\rm B}) = q\bar{\rho}_{\rm B} = -n_{\rm B}$, where
$z_{\rm A}$ and $z_{\rm B}$ denote locations in the bulk-like regions
of A and B, respectively; this will always be true provided that the
thicknesses of the slabs sufficiently exceed the screening
lengths. Evaluating the Euler--Lagrange equation at $z_{\rm A}$ and
$z_{\rm B}$, taking the difference, and recognizing that
$\beta\mu_{\rm R} = \ln\big(\Lambda^3\bar{\rho}\big) - c_{\rm
  R}^{(1)}([\bar{\rho}])$, we find
\begin{equation}\label{eq:electroEquil}
  \frac{\mu_{\mrm{B,R}} - \mu_{\mrm{A,R}}}{q} = -\big[\phi_\mrm{R}(z_\mrm{B}) - \phi_\mrm{R}(z_\mrm{A})\big],
\end{equation}
where $\mu_{\mrm{A,R}}$ and $\mu_{\mrm{B,R}}$ are the chemical
potentials of a homogeneous OCP with short-ranged interactions at
densities $\bar\rho_\mrm{A}$ and $\bar\rho_\mrm{B}$, respectively.
 
Equation~\ref{eq:electroEquil} has the form of a non-Faradaic Nernst
equation, in which the difference in the chemical contributions to
$\bar{\mu}$ is balanced by the difference in the electrostatic
contributions. While it is tempting to repeat the above procedure
without invoking LMFT, i.e.,
$(\mu_{\rm B}-\mu_{\rm A})/q = \phi_{\rm ext}(z_{\rm A}) - \phi_{\rm
  ext}(z_{\rm B})$, it is not straightforward to do so. The form of
$\phi_{\rm ext}$ shown in Fig.~\ref{fig:LMFT_potentials}(a) makes it
clear why; $\phi_{\rm ext}$ does not achieve a well-defined plateau,
making evaluation of the Euler--Lagrange equation in the bulk-like
regions ill-posed. In contrast, $\phi_{\rm R}$ contains contributions
from both the external charge density and the fluid, resulting in two
well-defined plateau regions, as shown in
Fig.~\ref{fig:LMFT_potentials}(c).

Although Fig.~\ref{fig:LMFT_potentials}(c) verifies
Eq.~\ref{eq:electroEquil}, it also makes clear that
$\phi_{\rm R}(z_{\rm B})-\phi_{\rm R}(z_{\rm A})$ fails to describe
the difference in the total electrostatic potential, \cite{wirnsberger_non-equilibrium_2016, cox_interfacial_2018, cox_theory_2022, cox_dielectric_2022}
\begin{equation}
  \phi_\mrm{tot}(z) = \int\!\mrm{d}\boldsymbol{r}^\prime\,\frac{n_\mrm{ext}(z^\prime) + q\rho(z^\prime)}{|\boldsymbol{r}-\boldsymbol{r}^\prime|}.
\end{equation}
To rationalize this observation, it is instructive to express
$\phi_{\rm R}$ in terms of its short- and long-ranged contributions,
\begin{multline}
  \label{eqn:phiR-decomp}
  \phi_{\rm R}(z) =
  \underbrace{\int\!\mathrm{d}\boldsymbol{r}^\prime\,n_{\rm ext}(z^\prime)v_0(|\boldsymbol{r}-\boldsymbol{r}^\prime|)}_{\phi_{{\rm ext},0}(z)} \\+
  \underbrace{\int\!\mathrm{d}\boldsymbol{r}^\prime\,\big[n_{\rm ext}(z^\prime) + q\rho(z^\prime)\big]v_1(|\boldsymbol{r}-\boldsymbol{r}^\prime|)}_{-\Delta\Phi(z)}.
\end{multline}
Substituting Eq.~\ref{eqn:phiR-decomp} into Eq.~\ref{eq:electroEquil}
and rearranging, we find 
\begin{equation}
  \label{eq:LMFT-equil}
  \frac{\mu_\mrm{B,R} - \mu_\mrm{A,R}}{q} + \big[\phi_\mrm{ext,0}(z_\mrm{B}) - \phi_\mrm{ext,0}(z_\mrm{A})\big] = \Delta \Phi (z_\mrm{B}) - \Delta \Phi (z_\mrm{A}).
\end{equation}

The right hand side of Eq.~\ref{eq:LMFT-equil} is the difference in
the long-range contribution to the total electrostatic potential
arising from both the inhomogeneous background charge and the fluid.
Provided $\kappa^{-1}\ll \min(H, L-H)$, this difference is
independent of $\kappa$, which is verified in
Fig.~\ref{fig:LMFT_potentials}(c) by comparing to
  $\phi_{\rm tot}(z_\mrm{B}) - \phi_{\rm tot}(z_\mrm{A})$. The
quantity
\begin{equation}
  \label{eq:phiAB}
  \Delta \Phi_\mrm{AB} \equiv \Delta\Phi(z_\mrm{B}) - \Delta\Phi(z_\mrm{A}) \quad\text{(no bias)},
\end{equation}
is the Galvani potential difference between A and B
under no external bias.
The left hand side of Eq.~\ref{eq:LMFT-equil} contains contributions
that only arise from short-ranged electrostatic interactions.

\section{Building a neural cDFT capacitor}
\label{sec:capacitor}

Having established how the electrochemical and Galvani potentials can
be understood within the LMFT framework, in this section we return to
our main goal; to build an electrochemical cell within cDFT in which
the conducting electrodes are modelled explicitly
[Fig.~\ref{fig:cDFTschematic}(b)].  To this end, we introduce a vacuum
region of thickness $d$ between A and B. The resulting external charge
density in the principal cell $(-L/2 \leq z < L/2)$ is
\begin{equation}
  \label{eq:capacitorBG}
  n^{(0)}_\mrm{ext}(z) =
  \begin{cases}
    n_\mathrm{A} & (- H - d/2 \leq z \leq -d/2), \\
    n_\mathrm{B} & (d/2 \leq z \leq  H + d/2), \\
    0 & \mrm{(otherwise)},      
  \end{cases}
\end{equation}
where, for simplicity, we have taken both electrodes to have the
same thickness such that the total cell period is $L = 2H + 2d$.

We also confine the OCP particles to a region within
$\ell = 0.018 \ell_\mathrm{B}$ of the electrode surfaces,
\begin{equation}
  \label{eq:Vext-confine}
  V^{(0)}_{\rm ext}(z) =
  \begin{cases}
    0 & (d/2 - \ell \leq |z| \leq  H + d/2 + \ell), \\
    \infty & \mrm{(otherwise).}
  \end{cases}
\end{equation}
As we discuss further in Sec. \ref{sec:circuits}, this confining
potential is not only for computational convenience; it serves as
  an important conceptual device that ensures charge transfer between
  the electrodes occurs via an external circuit. Finally, we
introduce an electrochemical bias to the system through an additional
piecewise-constant external electrostatic potential,
\begin{equation}
  \label{eqn:phi-bias}
  \phi^{(0)}_\mrm{bias} (z) = 
    \begin{cases}
        +\Psi/2 & (z \leq 0), \\[5pt]
        -\Psi/2 & (z > 0). 
    \end{cases}
\end{equation}
The periodic extensions, $V_{\rm ext}$ and $\phi_{\rm bias}$,
are defined in analogy with Eq.~\ref{eq:periodic-system}, and the
overall external electrostatic potential acting on the particles is
$\phi = \phi_\mrm{ext} + \phi_\mrm{bias}$.

\subsection{Structure and electrostatic potential differences}

\begin{figure*}[!t]
    \centering
    \includegraphics[width=17cm]{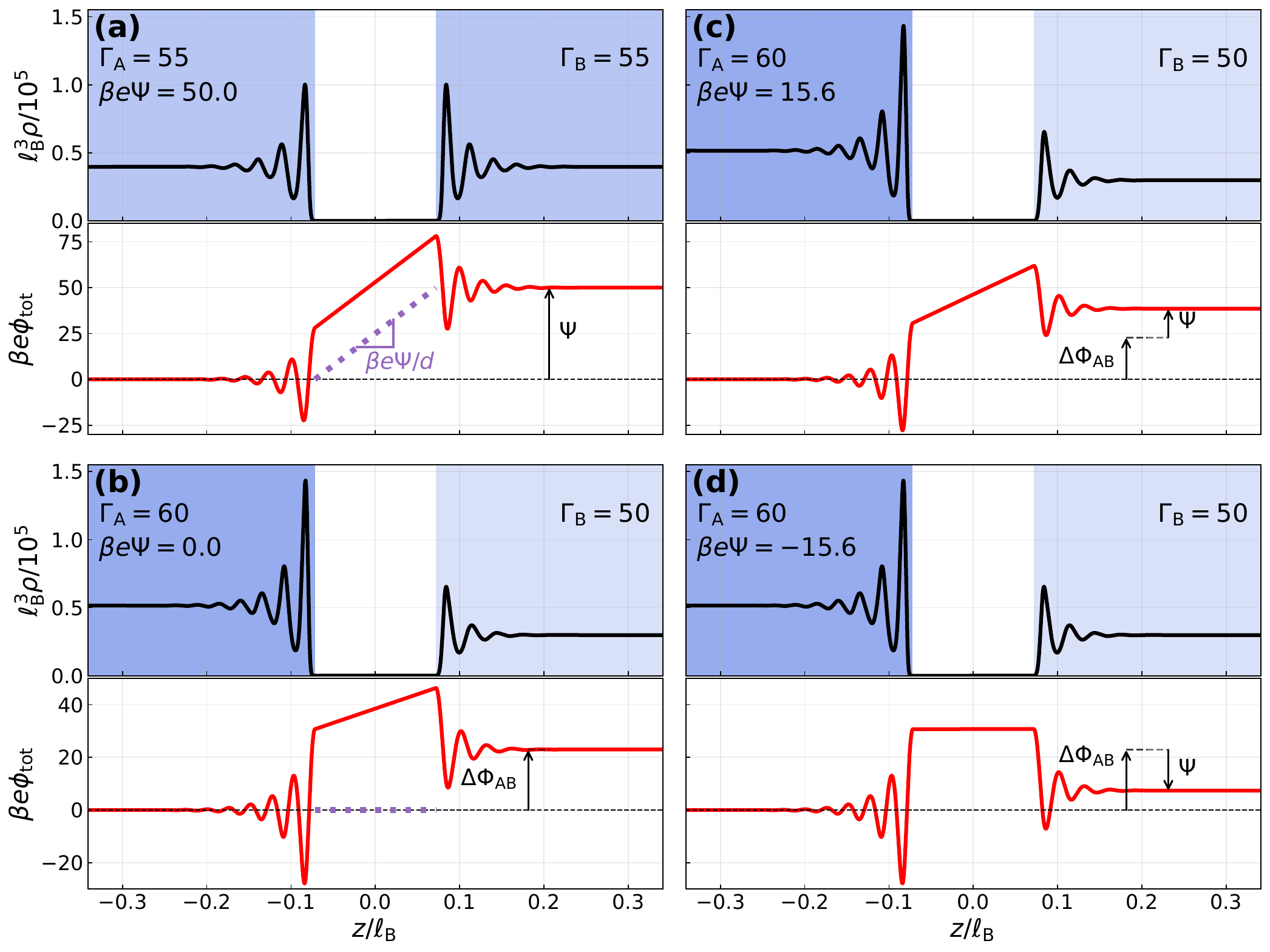}
    \caption{\textbf{Imposing electrochemical bias in the neural cDFT
        capacitor.} (a) Calculating equilibrium density profile for
      the $\Gamma_{\rm A} = \Gamma_{\rm B} = 55$ and $e\beta\Psi = 50$
      system results in an electric field in vacuum whose magnitude is
      well-approximated by $|E| = |\Psi|/d$, as indicated by the
      dotted line in the lower panel. (b) With $\Gamma_{\rm A} = 60$
      and $\Gamma_{\rm B} = 50$, a Galvani potential
      difference $\Delta\Phi_{\rm AB}$ is observed, even with
      $e\beta\Psi = 0$. Both interfacial dipole formation and charge
      transfer contribute to $\Delta\Phi_{\rm AB}$, as evidenced by
      the finite electric field in the vacuum. (c) Imposing
      $e\beta\Psi = 15.6$ increases the electric field in the
      vacuum. (d) Imposing $e\beta\Psi = e\beta\Psi_{\rm PZC} = -15.6$
      results in $Q=0$ (see Sec.~\ref{sec:circuits}) and zero electric
      field in vacuum. In all cases, $d = 0.14 \ell_\mathrm{B}$ and
      $H = 0.54 \ell_\mathrm{B}$}
    \label{fig:voltageProfiles}
\end{figure*}

Having established a framework for a neural cDFT capacitor, in
Fig.~\ref{fig:voltageProfiles}(a), we present results obtained with
$\Gamma_\mrm{A} = \Gamma_\mrm{B} = 55$, $e\beta\Psi = 50$,
$d=0.14 \ell_\mathrm{B}$ and $H=0.54 \ell_\mathrm{B}$. Despite the
relatively strong applied bias, we see that the density profiles in
the two electrodes are almost indistinguishable from each other. (In
Fig.~S6 we show that the small changes in density that occur
are localized to the interfacial region.) Nevertheless,
inspection of the electrostatic potential profiles confirms the
expected behavior; the resulting potential difference between the
electrodes is equal to the applied bias, and we observe an electric
field in the vacuum region. Measuring this field, we find that it assumes a value consistent with that of an ideal parallel-plate capacitor, \(|E| = |\Psi|/d\).

Figure~\ref{fig:voltageProfiles}(b) shows results obtained for
$\Gamma_{\rm A} = 60$, $\Gamma_{\rm B} = 50$, and $e\beta\Psi =
0$. From our discussion in Sec.~\ref{sec:inhomOCP} we anticipate, and
indeed observe, a Galvani potential difference between the electrodes
even in the absence of an applied bias. What becomes clear in this
two-electrode picture is that two competing mechanisms are in place to
achieve $\Delta\Phi_{\rm AB}$. First, interfacial reorganization of
the OCP particles leads to surface dipoles, resulting in potential
jumps across the interfaces. Second, charge transfer between the
electrodes can occur, resulting in an electric field in the vacuum
region between the electrodes. It is apparent from
Figure~\ref{fig:voltageProfiles}(b) that both mechanisms occur;
we observe an electric field in the vacuum, whose magnitude, however,
is visibly less than $|\Delta\Phi_{\rm AB}|/d$.

Keeping $\Gamma_{\rm A} = 60$ and $\Gamma_{\rm B} = 50$, but now
imposing a bias $e\beta\Psi = 15.6$, we find
[Fig.~\ref{fig:voltageProfiles}(c)] that the overall potential
difference between the electrodes is a simple sum of the Galvani
potential and the applied bias:
\begin{equation}
  \Delta\Phi(z_{\rm B}) - \Delta\Phi(z_{\rm A}) = \Delta \Phi_\mrm{AB} + \Psi.
\end{equation}
Similar to the $e\beta\Psi = 0$ case, the total field in the vacuum is
less than $|\Delta\Phi_{\rm AB}+\Psi|/d$, owing to contributions to
the Galvani potential from the surface dipoles.  We find, however,
that the change in this field is well described by $|\Psi|/d$,
indicating that the system responds to external biases only though
charge transfer. Changing the sign of the bias,
$e\beta\Psi = -15.6$, results in zero field between the electrodes
[Fig.~\ref{fig:voltageProfiles}(d)]. As we discuss further in
Sec. \ref{sec:circuits}, $e\beta\Psi = -15.6$ corresponds to the
potential of zero charge (PZC) for this system. Comparing density
profiles in both Figs.~\ref{fig:voltageProfiles}(c) and~(d) to
Fig.~\ref{fig:voltageProfiles}(b), we again see that applying a bias
barely affects the average structure.

Finally, we note that, due to our use of periodic boundary
  conditions, and the fact that the explicit electrodes screen any
  electric fields between periodic replicas, the overall system that
  we investigate corresponds to an infinite set of parallel-plate
  capacitors, each with the same $\Psi$ and $Q$. The appropriate
  equivalent circuit model is therefore an infinite set of capacitors
  in parallel.

\subsection{Reversible work and capacitance}

Our results for the two-electrode system thus far provide strong
  evidence that $\Psi$ is a meaningful electrochemical bias. Our
  analysis, however, has been purely structural in nature. An
  appealing aspect of cDFT is that the same functional that generates
  the equilibrium structure through minimization also provides direct
  access to the grand potential when evaluated at equilibrium,
\begin{equation}
  \label{eq:grandpot}
  \Omega = \varOmega_{V}[\rho].
\end{equation}
Here, we confirm $\Psi$'s role as a meaningful electrochemical bias by
evaluating the reversible work to transfer charge between the
electrodes.

The reversible work associated with charging the electrodes is simply
obtained from the difference in grand potentials obtained with and
without the bias,
\begin{equation}
  \label{eqn:work-GP}  
  w(\Psi) = \Omega(\Psi) - \Omega(0).
\end{equation}
Even though in general $w$ contains contributions beyond those simply
to transfer charge against an electrostatic potential, its derivative
with respect to $\Psi$ yields the charge on one of the electrodes,
\begin{equation}
  \label{eqn:DeltaQ_fenergy}
  Q(\Psi) = -\bigg(\frac{\partial w}{\partial\Psi}\bigg)_T.
\end{equation}
Comparing $Q(\Psi)$ obtained from Eq.~\ref{eqn:DeltaQ_fenergy} against
that obtained directly from the structure,
\begin{equation}
  \label{eqn:DeltaQ_struct}
  Q(\Psi) = A\int_{\rm B}\!\mathrm{d}z\,\big[n_{\rm B} + q\rho(z;\Psi)\big],
\end{equation}
then provides a consistency check of the functional
$\varOmega_{\rm V}$. Alternatively, we can compute the
electrical work to charge the capacitor directly from the structure,
\begin{equation}
  \label{eqn:work-struct}
  w(\Psi) = - \int_0^\Psi Q(\Psi^\prime) \mathrm{d} \Psi^\prime,
\end{equation}
and compare to results obtained with Eq.~\ref{eqn:work-GP}.

\begin{figure}[!t]
    \centering
    \includegraphics[width=8.5cm]{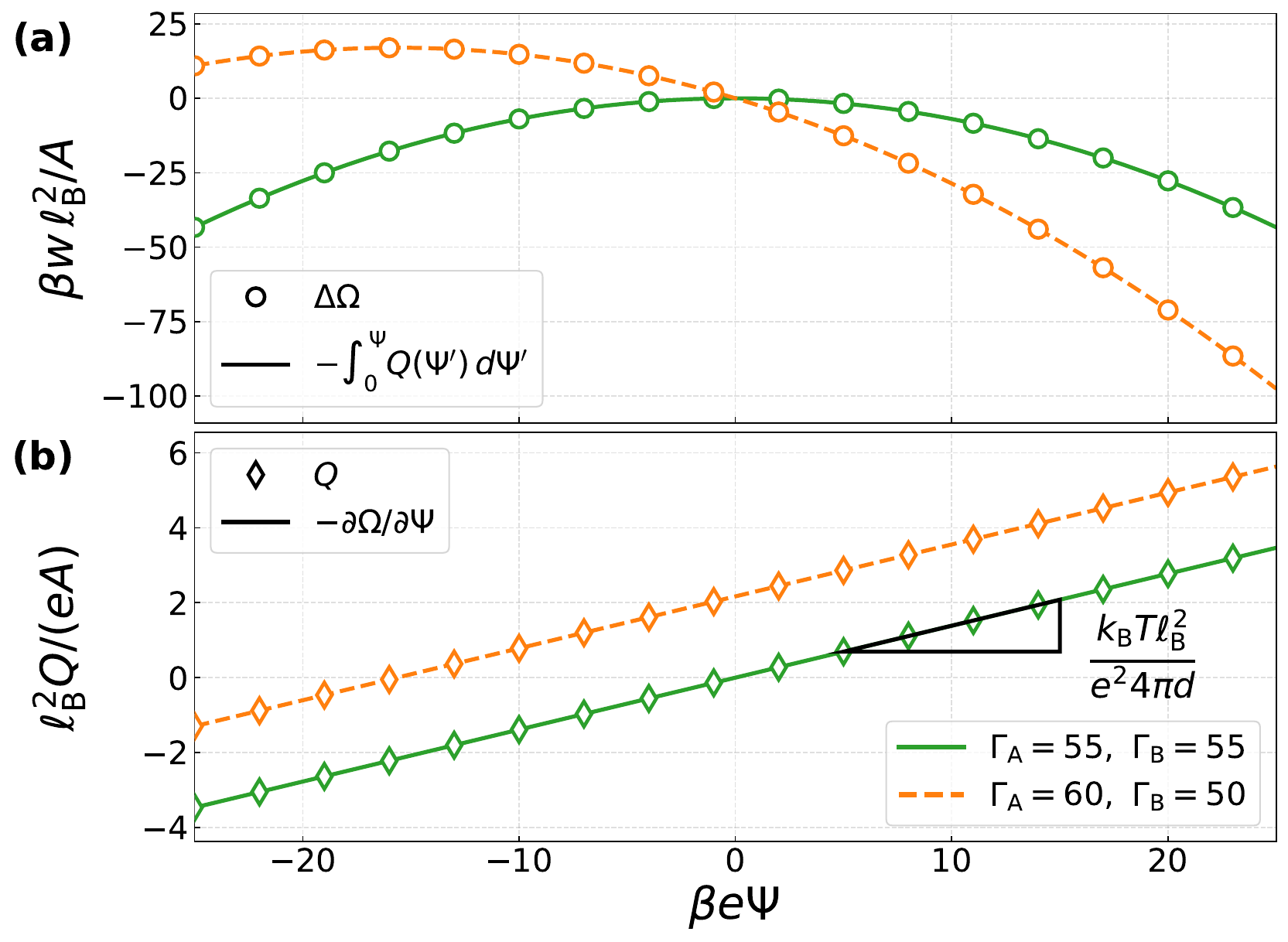}
    \caption{\textbf{Thermodynamics of charging and capacitance.}
        (a) The reversible work $w(\Psi)$ (Eq.~\ref{eqn:work-GP})
        obtained directly from neural cDFT (symbols) is parabolic,
        and, for the symmetric system
        ($\Gamma_{\rm A} = \Gamma_{\rm B} = 55.0$, shown in green) is
        centered at $e\beta\Psi = 0$. For the asymmetric system
        ($\Gamma_{\rm A} = 60.0$ and $\Gamma_{\rm B} = 50.0$, shown in
        orange), a maximum is located at
        $e\beta\Psi = e\beta\Psi_{\rm PZC} = -15.6$. Fitting these
        curves to a parabola and differentiating provides an estimate
        of $Q$ that agrees well with that obtained directly from the
        structure, as shown in (b). The gradient of $Q$ vs $\Psi$ gives
        $C_{\rm diff}$, which for the values of $\Gamma$ we
        investigate, agrees well with the ideal result
        (Eq.~\ref{eq:IdealCapacitor}).}
    \label{fig:voltageThermo}
\end{figure}

In Fig.~\ref{fig:voltageThermo}(a) we present $w$ obtained directly
from neural cDFT with $\Gamma_{\rm A} = \Gamma_{\rm B} = 55$. Fitting
these data to a parabola and taking the derivative, we find good
agreement with $Q(\Psi)$ obtained via the structural route
(Eq.~\ref{eqn:DeltaQ_struct}), as shown in
Fig.~\ref{fig:voltageThermo}(b). Having established consistency
between Eqs.~\ref{eqn:work-GP} and \ref{eqn:work-struct}, and
Eqs.~\ref{eqn:DeltaQ_fenergy} and~\ref{eqn:DeltaQ_struct}, the
capacitance then follows directly from Eq.~\ref{eqn:Cdiff-def}. For
the range of $\Gamma$ that we investigate, we expect the OCP to
reasonably approximate a perfect conductor. As shown in
Fig.~\ref{fig:voltageThermo}(b), the gradient of $Q$ vs $\Psi$ is
indeed well approximated by Eq.~\ref{eq:IdealCapacitor}, confirming
that the OCP provides a reasonable model for conducting electrodes.

We have also obtained $w$ for the asymmetric cell with
$\Gamma_{\rm A} = 60$ and $\Gamma_{\rm B} = 50$. Here, we observe that
the parabola is shifted relative to the symmetric case, with a maximum
occurring at $e\beta\Psi \approx -15.6$, consistent with the PZC found
earlier [see
Fig.~\ref{fig:voltageProfiles}(d)]. Fig.~\ref{fig:voltageThermo} also
confirms that charge transfer contributes to the Galvani potential
difference, with $Q\ell_{\rm B}^2/A \approx 2e$ at $\beta e\Psi =
0$. These results with the asymmetric cell demonstrate that, even in
the absence of a fluid, an explicit representation of the electrodes
gives rise to nontrivial behaviors that might otherwise be challenging
to model within the cDFT framework.

\subsection{Statistical mechanical circuitry with constraints}
\label{sec:circuits}

In building the two-electrode cell, we introduced a confining
potential (Eq.~\ref{eq:Vext-confine}) that keeps the OCP particles
localized to either electrode A or electrode B. While
  $V^{(0)}_{\rm ext}$ is not uniquely defined, it plays an important
  conceptual role in defining the system, as it prevents a
  ``short-circuit'' whereby the OCP particles occupy the vacuum
  region. Confining the OCP particles in this manner also allows us to
  unambiguously determine the charge on an electrode, a property that
  we exploit below to model open-circuit conditions.

In our calculations for the two-electrode cell presented in
Sec.~\ref{sec:capacitor}, we specified $\Psi$ and, from the
equilibrium densities, determined $Q$. Conversely, given $Q$ we could
aim to find the corresponding $\Psi$. To this end, a
  computationally efficient approach is to impose an additional
  constraint on the difference in charge between the electrodes
\begin{equation}
  \label{eqn:Q-constraint-def}
  Q_{\rm B} - Q_{\rm A} = 2Q,
\end{equation}
which, as we also enforce electroneutrality, results in
  $Q_{\rm B} = -Q_{\rm A} = Q$. Our constrained functional is then
  modified,
\begin{widetext}
  \begin{equation}
    \label{eqn:Q-constraint}
    \tilde\varOmega_V [\varrho,\mu^\ast,\Psi^\ast] = \varOmega_V[\varrho] - \mu^\ast\int_{-L/2}^{L/2}\!\mathrm{d}z\,\big[ n_{\rm ext}(z)/q + \varrho(z)\big] - \frac{\Psi^\ast}{2}\Big\{ \int_{-L/2}^{L/2} \mathrm{d}z \operatorname{sgn}(z)\big[ n_{\rm ext}(z) + q\varrho(z)\big] + 2Q/A\Big\},
  \end{equation} 
\end{widetext}
where $\Psi^\ast$ is the Lagrange multiplier that enforces
Eq.~\ref{eqn:Q-constraint-def}. We then self-consistently solve for
the stationarity conditions
$\delta\tilde\varOmega_V/\delta\varrho(z)=0$,
$\partial\tilde\varOmega_V/\partial\mu^\ast=0$, and
$\partial\tilde\varOmega_V/\partial\Psi^\ast=0$. Placing this extra
constraint on the system amounts to holding the two electrodes in
electrical isolation from each other, but with each electrode grounded
to its own reservoir with chemical potentials
$\mu_{\rm A} = \bar{\mu}+q\Psi^\ast/2$ and
$\mu_{\rm B} = \bar{\mu}-q\Psi^\ast/2$, as depicted schematically in
Figs.~\ref{fig:cDFTschematic}(b) and~(c).

As we observed in Figs.~\ref{fig:voltageProfiles}(b)
  and~\ref{fig:voltageThermo}(b), asymmetric electrodes can
lead to a spontaneous transfer of charge in the absence of a bias. A
case of special interest is then to determine the bias,
$\Psi_{\rm PZC}$, required to achieve $Q=0$. Minimizing the
  constrained functional (Eq.~\ref{eqn:Q-constraint}) for the
  two-electrode system discussed in Fig.~\ref{fig:voltageProfiles}(d)
  ($\Gamma_{\rm A} = 60$ and $\Gamma_{\rm B} = 50$), results in
$e\beta\Psi_{\rm PZC} = -15.6$. As discussed previously, the absence
of an electric field in the vacuum between the electrodes
[Fig.~\ref{fig:voltageProfiles}(d)] confirms the procedure.

Together with global electroneutrality, the additional constraint in
Eq.~\ref{eqn:Q-constraint} (cf. Eq.~\ref{eq:constrainedMin}) provides
a strategy to model an open circuit. Removing the $Q$-constraint
effectively closes the circuit and allows charge to redistribute
between the electrodes, under a bias $\Psi$ that is now specified
rather than determined. Upon coupling such a two-electrode cell to an
electrolyte or polar fluid, the ability to switch between open and
closed circuits will prove useful in constructing ``blue energy''
cycles \cite{brogioli_extracting_2009, sales_direct_2010,
  hartel_heat--current_2015, logan_membrane-based_2012,
  siria_new_2017}, in which the thermodynamic state of the confined
fluid is varied subject to either constant $Q$ or constant $\Psi$
conditions.

\section[]{Summary and Outlook}
\label{sec:conclusion}

In this work, we have constructed a neural classical density
functional theory \cite{Sammuller2023} for the inhomogeneous
one-component plasma. To account for long-ranged correlations arising
from the Coulomb interactions between OCP particles, we have employed
local molecular field theory \cite{rodgers_local_2008,
  chen_local_2006, rodgers_interplay_2008, archer_relationship_2013},
building on previous successful applications to ionic and polar fluids
\cite{Bui2025prl, bui2025dielectro, bui_first_2025}. Beyond just a
computational device, with the LMFT formalism we showed that
well-defined notions of ``chemical'' and ``electrostatic''
contributions to the electrochemical potential could be identified
\cite{newman_electrochemical_2012, boettcher_potentially_2021}, in the
sense that a direct connection to the microscopic partition function
is maintained.

We used this neural cDFT with LMFT of the inhomogeneous OCP to build a
two-electrode parallel-plate capacitor in which the electrodes were
represented explicitly. We showed that, in the case where the two
electrodes have the same background charge, the electric field
generated between the electrodes is precisely that expected from the
imposed electrochemical bias. In cases where the background charge
between the electrodes differs, we found that contributions to the
Galvani potential difference arise from both spontaneous charge
transfer between electrodes, and surface dipoles at the electrodes'
interfaces. Importantly, we demonstrated that the reversible work
to impose a bias---obtained directly from the machine-learned
  free energy functional---is consistent with the charge accumulated
on the electrodes.

Constraints have also played a central role in the formalism. In all
calculations we have presented, global electroneutrality has been
imposed; when this is the only constraint placed upon the system, it
amounts to placing the two electrodes in electrical contact with each
other, allowing charge transfer in response to an imposed bias. We
further showed that imposing an additional constraint of fixed charge
difference between the electrodes amounts to holding the cell in open
circuit, as we demonstrated explicitly by calculating the potential of
zero charge for an asymmetric system.

Looking forward, a natural progression will be to include an
electrolyte or polar fluid between the electrodes. Previous studies in
which the electrodes have been treated implicitly have shown cDFT to
be a powerful technique for calculating the reversible work associated
with thermodynamic cycles that involve electric double layer charging
and discharging \cite{cats_capacitance_2022,
  cats_differential_2021}. Combined with recent progress in treating
ionic and polar fluids within the neural cDFT framework \cite{bui2025dielectro, bui_first_2025}, our
explicit treatment of the electrodes provides a platform from
which to study how properties such as finite electrode screening
length and electrode asymmetry affect such thermodynamic cycles \cite{comtet_nanoscale_2017, scalfi_semiclassical_2020, scalfi_microscopic_2021, serva_effect_2021}. In
particular, the ability to switch between constant-$Q$ and
constant-$\Psi$ conditions makes the framework well suited to
understanding blue energy cycles \cite{brogioli_extracting_2009, sales_direct_2010, hartel_heat--current_2015, logan_membrane-based_2012, siria_new_2017}.

\section[]{Methods}
\label{sec:methods}
\subsection{Training data generation}
We generate the simulation data used to train the
$c^{(1)}_{\rm R}(z;[\rho])$ neural network using grand canonical Monte
Carlo (GCMC) simulations subject to randomly generated external
potentials of the form \cite{Sammuller2023}
\begin{equation}
  V_\mathrm{ext}^{\rm (sl)}(z) = \sum_{n=1}^4 A_n \sin \left( \frac{2\pi n z}{L_z} + \theta_n \right) + \sum_{n=1}^4 B_n^\mathrm{lin}(z),
\end{equation}
where $L_z$ is the simulation box length in the $z$ direction. The
phases, $\theta_n$, were chosen uniformly over the interval $[0,2\pi)$
and the amplitudes $A_n$ were taken from an unbiased normal
distribution with variance $10.0(k_\mathrm{B}T)^2$ and zero
mean. The second term defines up to four piecewise linear functions
\begin{equation}
  B_n^\mathrm{lin}(z) = 
  \begin{cases}
    V_1 + \frac{V_2 - V_1}{z_2-z_1}(z-z_1) & (z_1 < z < z_2), \\
    0 & (\mathrm{otherwise}), 
  \end{cases}
\end{equation}
where $z_1$ and $z_2$ were chosen randomly from a uniform distribution
and satisfy $0 < z_1 < z_2 < L_z$. The magnitudes $V_1$ and $V_2$ were
sampled from an unbiased normal distribution with variance
$20(k_\mathrm{B}T)^2$. Simulations of the short-ranged system were
performed in cubic simulation cells with $L_z=0.15 \ell_\mathrm{B}$
under periodic boundary conditions. The chemical potential of each
simulation was randomly chosen in the range
$\beta\mu_{\rm R} \in [0.0, 140.0]$ and the thermal wavelengths were
set to $\Lambda = \ell_\mathrm{B}$. To fix the valency scaled Bjerrum
length, $\ell_\mathrm{B} = \beta q^2$, we set $q=-0.5e$ and
$T=300$\,K.

We also used external potentials with the form
\begin{equation}\label{eq:tanh}
  V_\mathrm{ext}^{\rm (t)}(z) = A_{\rm t} \tanh \left( B_{\rm t} \cos \left( \frac{2\pi z}{L_z} \right) \right),
\end{equation}
where $\beta A_{\rm t} \in [-75,75]$ and $B_{\rm t}\in [1.0,5.0]$ were
chosen randomly from uniform distributions. In total, we performed
1128 GCMC simulations with $V_{\rm ext}^{\rm (sl)}$ and 510
simulations with $V_{\rm ext}^{\rm (t)}$. One fifth of the simulations
were used for each of the test and validation sets and the remaining
three fifths were used as the training set.

In each simulation, the particle density profiles were sampled on a
grid-spacing $\Delta z = 2 \times 10^{-4} \ell_\mathrm{B}$, and
target data were obtained from the relation
\begin{equation}
  c^{(1)}_{\mathrm{R}} (z;[\rho]) = \ln (\Lambda^3 \rho_{\rm R}(z) ) + \beta V_\mathrm{ext} (z) - \beta \mu_{\rm R}. 
\end{equation}
The short-ranged system was defined by setting
$\kappa^{-1} = 0.025 \ell_\mathrm{B}$.  Simulations were performed
using our own GCMC code available on \texttt{GitHub}
(https://github.com/annatbui/gcmc) or \texttt{Zenodo}
\cite{bui_annatbuigcmc_2026}.

\subsection{MD simulations for neural network validation}

MD simulations of the long-ranged system were performed using the
\texttt{LAMMPS} simulation package \cite{LAMMPS}. Simulation boxes
were cuboidal, with $L_z$ chosen to match the relevant cDFT
calculation, and $L_x = L_y$ chosen to achieve a reasonable number of
particles $N$ (typically
$0.14 \ell_\mathrm{B} \leq L_x \leq 0.21 \ell_\mathrm{B}$ and
$200 \leq N \leq 1000$). Dynamics were propagated using the velocity
Verlet algorithm with a time-step of 1 fs, and temperature was
maintained using the Langevin thermostat
\cite{schneider_molecular-dynamics_1978}. Each system was equilibrated
for 20 ps and production runs were performed for at least 5 ns in the
NVT ensemble.

Long-ranged electrostatic interactions were evaluated using
particle-particle-particle mesh Ewald summation \cite{hockney_computer_2021}
using a $0.07 \ell_\mathrm{B}$ cut off in real space such that the
relative RMS error in forces was $10^{-6}$ (referenced to the force
between two test charges at a separation of $0.007
\ell_\mathrm{B}$ \cite{kolafa_cutoff_1992}). 
In Fig.~S2 and S3, we compare density profiles
obtained with neural cDFT against those obtained from MD simulations
for a range of junctions similar to those in
Fig.~\ref{fig:LMFT_potentials}.

\subsection{Neural network training}
We trained a single neural network to represent $c^{(1)}_{\rm R}$. The
network comprised four fully-connected layers, with 128, 64, 32 and 16
nodes respectively and swish activation functions, implemented in
\texttt{Keras/TensorFlow} using the Adam optimizer
\cite{kingma2015adam}. The training was performed on an \texttt{NVIDIA
  L40S} GPU and completed in under an hour. The model was trained for
100 epochs in batches of size 128 using the mean squared error as the
loss function. The learning rate followed cosine annealing from
$10^{-4}$ to $10^{-6}$. The best model according to validation loss
was checkpointed, and early stopping with a patience of 10 epochs was
used.

The density profiles generated using the procedure described above
were split into windows of width $L_\mathrm{w} = 0.05 \ell_\mathrm{B}$
centred on the point at which $c^{(1)}_{\rm R}$ is evaluated. The
resulting model achieved a mean absolute error of 0.1337 in
$c^{(1)}_{\rm R}$ predictions over the validation set, which is in
line with the estimated noise of the underlying simulation data. In
Fig.~S1, we also compare density profiles obtained with neural cDFT
for the short-ranged system against GCMC simulations.

\subsection{Neural cDFT calculations}
The Euler-Lagrange equation (Eq. \ref{eq:EL}) was solved
self-consistently using mixed-Picard iteration. To evaluate the
grand potential, we used Eq. \ref{eq:OCPgrandpot} with
$\mathcal{F^{(\mathrm{ex})}_\mathrm{intr}}$ obtained via functional
line integration \cite{Sammuller2023},
\begin{equation}
  \frac{\beta \mathcal{F^{(\mathrm{ex})}_\mathrm{intr}}}{A} = - \int_0^1 \!\mathrm{d} \lambda\int\!\mathrm{d}z\, \Delta \rho(z) c^{(1)}(z;[\lambda \rho - (1-\lambda) \rho_\mathrm{ref}]), 
\end{equation}
where $\Delta\rho(z) = \rho(z) - \rho_\mathrm{ref}(z)$ and
$\rho_\mathrm{ref}$ is the density profile obtained at $\Psi=0$.

\begin{acknowledgments}
  Via our membership of the UK's HEC Materials Chemistry Consortium,
  which is funded by EPSRC (EP/X035859), this work used the Advanced
  Research Computing High End Resource (ARCHER2) UK National
  Supercomputing Service. This work has also made use of the Hamilton
  HPC Service of Durham University.  A.T.B. acknowledges funding from
  the Oppenheimer Fund and Peterhouse College, University of
  Cambridge. A.T.B. is now supported by a Stanford Science
  Fellowship. S.J.C. is a Royal Society University Research Fellow
  (Grant No. URF\textbackslash R1\textbackslash 211144) at Durham
  University.
\end{acknowledgments}

\bibliography{references}

\end{document}


\title{Supporting Information: Conducting electrodes in neural classical density functional theory}

\author{Dominic P. W. Thomas}
\affiliation{Department of Chemistry, Durham University, South Road,
  Durham, DH1 3LE, United Kingdom}

\author{Anna T. Bui}
\affiliation{Yusuf Hamied Department of Chemistry, University of
  Cambridge, Lensfield Road, Cambridge, CB2 1EW, United Kingdom}
\affiliation{Department of Chemistry, Stanford University, California 94305, USA}

\author{Connie J. Fairchild}
\affiliation{Yusuf Hamied Department of Chemistry, University of
  Cambridge, Lensfield Road, Cambridge, CB2 1EW, United Kingdom}

\author{Stephen J. Cox}
\email{stephen.j.cox@durham.ac.uk}
\affiliation{Department of Chemistry, Durham University, South Road,
  Durham, DH1 3LE, United Kingdom}

\date{\today}

\maketitle

\tableofcontents
\newpage

\section{Neural functional training and validation} 
\subsection{Validating $c^{(1)}_{\rm R}$}

\begin{figure}[h!]
  \centering
  \includegraphics[width=0.9\linewidth]{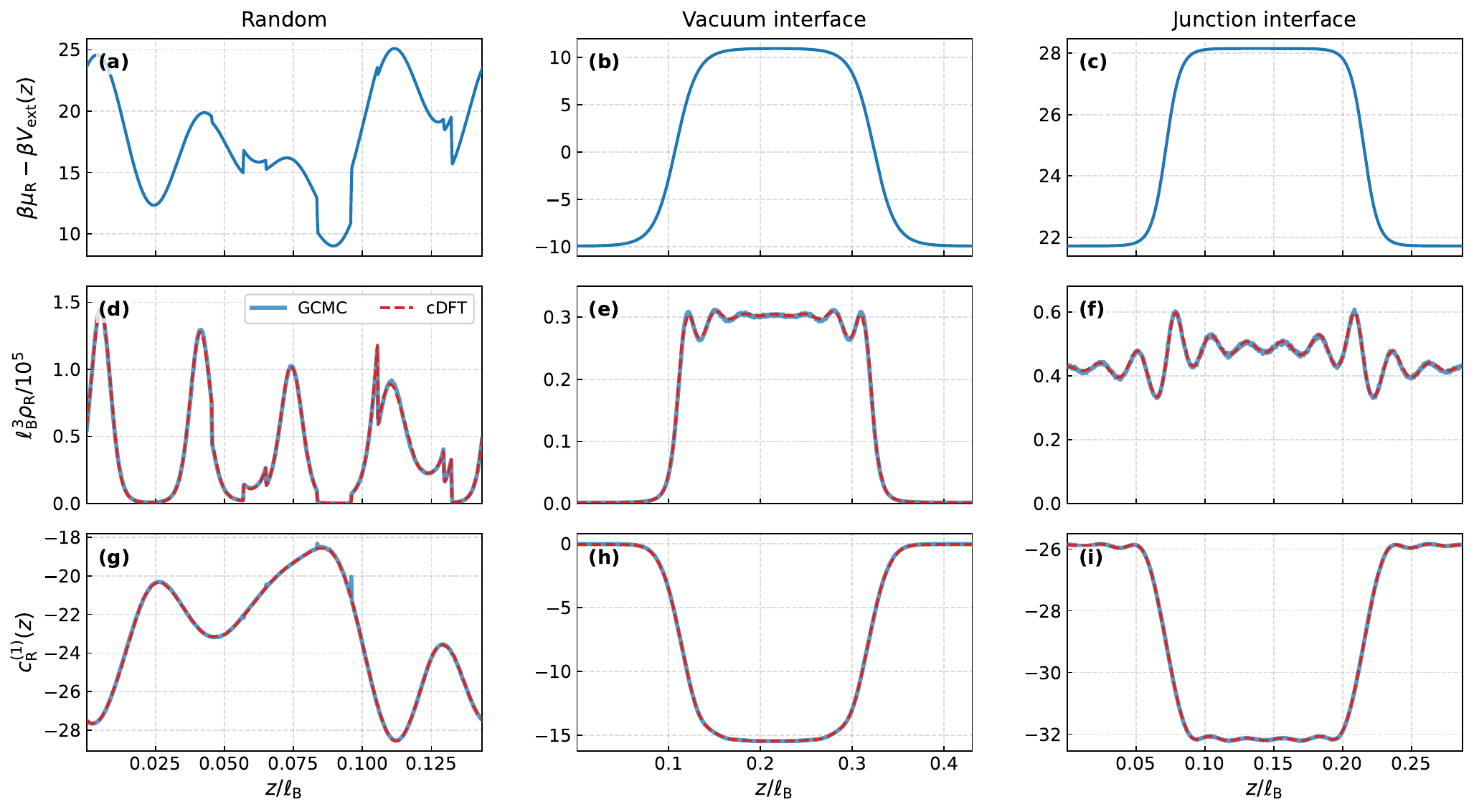}
  \caption{Self-consistent validation of the short-ranged neural cDFT
    functional against GCMC simulations for representative random
    (left), vacuum-interface (middle), and junction-interface (right)
    external potentials. Top row (a--c): applied local chemical
    potential $\beta\mu_{\mathrm{R}} - \beta V_{\mathrm{ext}}(z)$;
    middle row (d--f): equilibrium density profiles,
    $\ell_{\mathrm{B}}^{3}\rho_{\mathrm{R}}/10^{5}$, from GCMC (solid
    blue) and neural cDFT calculations (dashed red); bottom row
    (g--i): corresponding short-ranged $c_{\mathrm{R}}^{(1)}(z)$.}
    \label{fig:srValidation}
\end{figure}

One fifth of the short-ranged GCMC data \cite{bui_annatbuigcmc_2026} (272 simulations in total,
comprising 224 random potentials, 25 vacuum interfaces, and 23
junction interfaces) was held back from neural network training to act
as a test set for the neural functional. In
Fig. \ref{fig:srValidation} we show a comparison of the $\rho$ and
$c^{(1)}_{\rm R}$ determined through both a self-consistent
minimization of the neural functional and through GCMC simulation for
examples for each of the training potential types discussed in
Eqs. (39--41).  In all three cases, we observe excellent agreement
with simulation.

\begin{figure}[h!]
  \centering
  \includegraphics[width=0.9\linewidth]{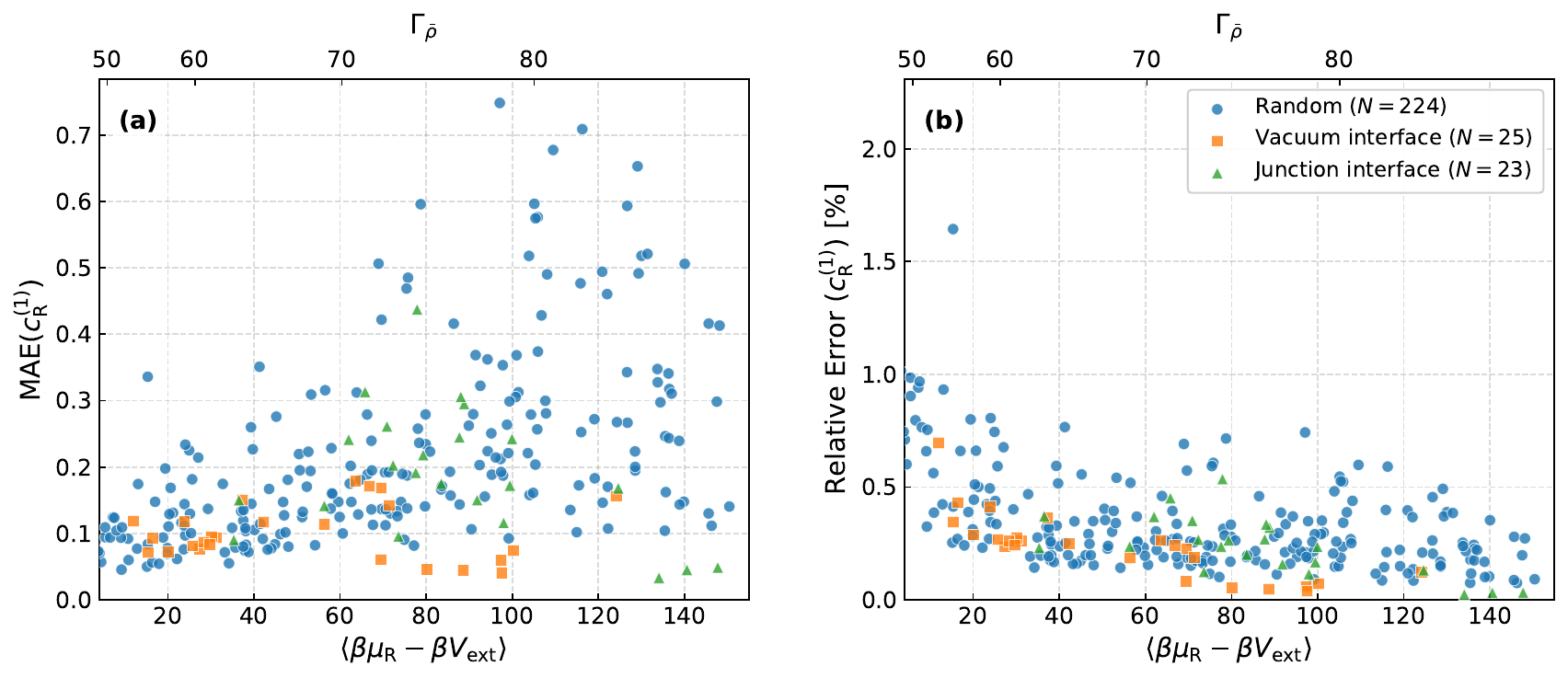}
  \caption{Direct evaluation of the short-ranged neural functional
    $c_{\mathrm{R}}^{(1)}[\rho_{\mathrm{GCMC}}]$ against GCMC across
    all $N = 272$ held-out test set simulations (bins with
    $\ell_\mathrm{B}^{3}\rho_{\mathrm{GCMC}} \leq 274$ excluded),
    plotted against the mean local chemical potential
    $\langle \beta\mu_{\mathrm{R}} - \beta V_{\mathrm{ext}} \rangle$
    and the corresponding OCP $\Gamma_{\bar{\rho}}$ computed from each
    simulation's mean density $\bar{\rho}$. (a)
    $\mathrm{MAE}(c_{\mathrm{R}}^{(1)})$ and (b) relative error
    [$100 \times \mathrm{MAE}(c_{\mathrm{R}}^{(1)}) / \langle
    |c_{\mathrm{R}}^{(1)}| \rangle$] for random (blue circles),
    vacuum-interface (orange squares), and junction-interface (green
    triangles) test potentials.}
    \label{fig:testMAE}
\end{figure}

To quantify the accuracy of the neural functional across the whole
test set, we compute the mean averaged error (MAE) in
$c^{(1)}_\mathrm{R}$ for each simulation. The MAE is calculated as
\begin{equation}
  \mathrm{MAE}(c^{(1)}_{\rm R}) = \left| c^{(1)}_{R,\mathrm{GCMC}}(z) - c^{(1)}_{R}(z;[\rho_\mathrm{GCMC}]) \right|, 
\end{equation}
where $c^{(1)}_{R,\mathrm{GCMC}}(z)$ is the one-body direct
correlation function determined through GCMC simulation and
$c^{(1)}_{\rm R}(z;[\rho_\mathrm{GCMC}])$ is the value computed using
the neural functional evaluated directly on the simulation
density profile $\rho_\mathrm{GCMC}$.  While the MAE is seen to
increase gradually for greater $\Gamma_{\bar{\rho}}$ values
[Fig~\ref{fig:testMAE}(a)], the relative error [Fig~\ref{fig:testMAE}
(b)] remains largely below $0.5 \%$ for the $45 \leq \Gamma \leq 75$
range we focus on in the main paper.  The average MAE across the whole
test set is $0.2 \ (0.34 \%)$.  This indicates that the error in the neural functional is small in both absolute and relative terms. The noise in $c^{(1)}_{\rm R}$ obtained from the GCMC simulations is estimated to be $0.041$, using a three-point second-difference
estimator.

\subsection{Validating neural cDFT + LMFT}

\begin{figure}[h!]
  \centering
  \includegraphics[width=\linewidth]{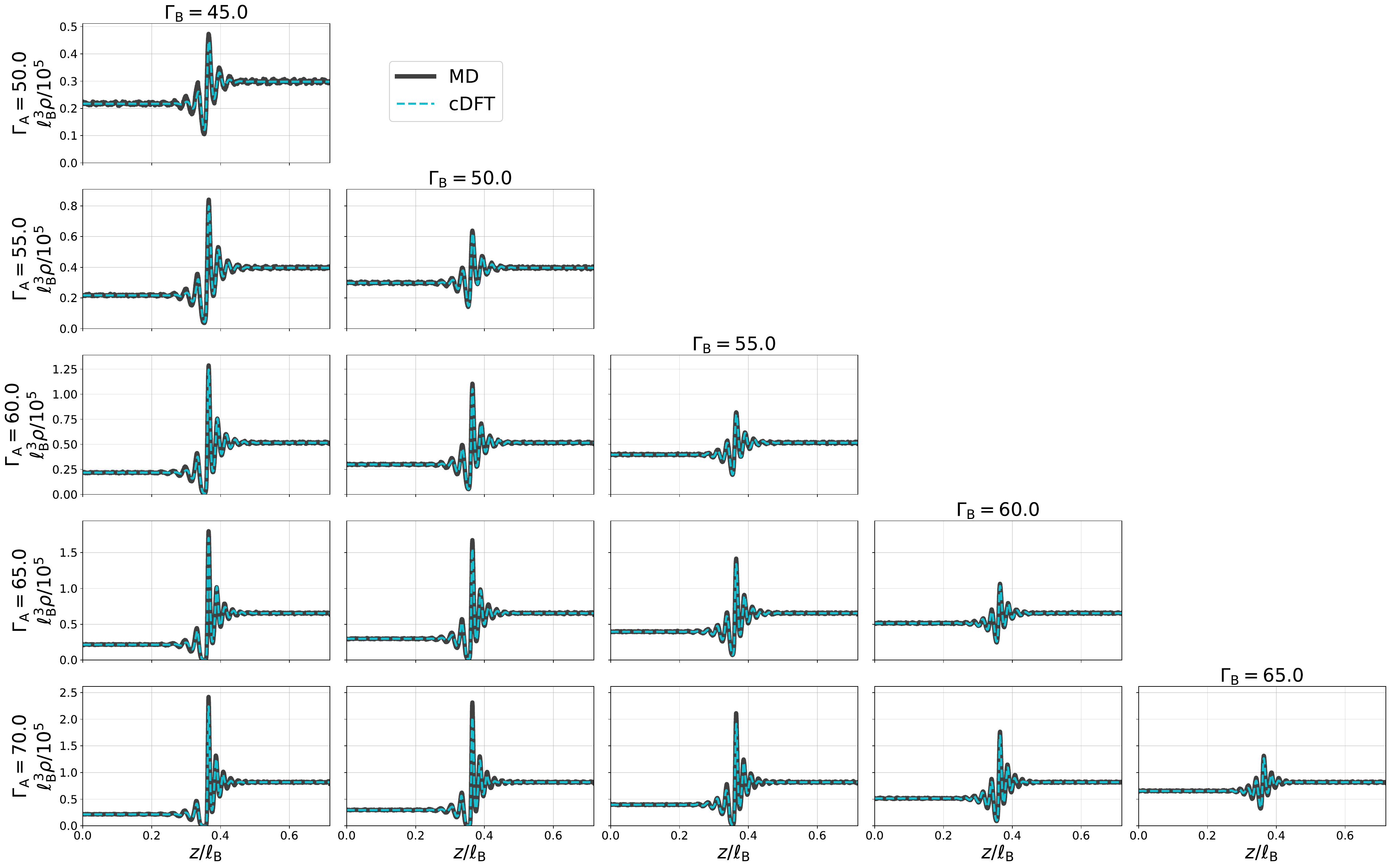}
  \caption{Validation of neural cDFT + LMFT across a range of
      interfacial systems as described in Sec.~III of the main
      paper. Here, the external potentials arise only from an
      inhomogeneous background charge, as described by Eq. 19.}
  \label{fig:lrValidation_junc}
\end{figure}

\begin{figure}[h!]
  \centering
  \includegraphics[width=\linewidth]{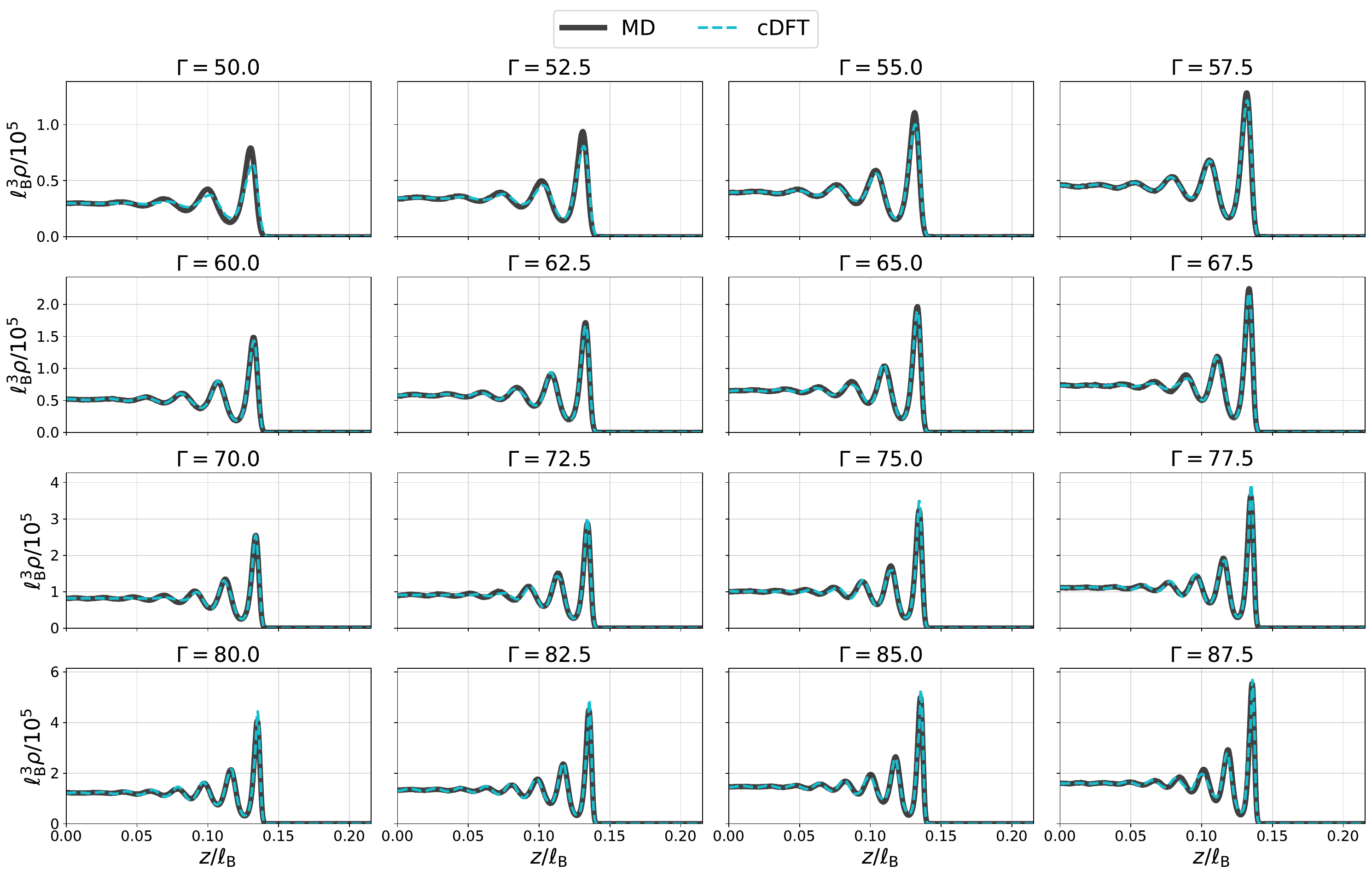}
  \caption{Validation of neural cDFT + LMFT across a range of
      OCP-vacuum interfaces relevant to the main paper. Here, external
      potentials arise only from an inhomogeneous background charge,
      as described by Eq. 19, with $\Gamma_\mathrm{B} = 0$}
  \label{fig:lrValidation_vac}
\end{figure}

In Fig.~\ref{fig:lrValidation_junc} we present density profiles
  for the OCP in the presence of two piecewise uniform regions of
  background charge, as described in Sec. III of the main paper, for
  combinations of $\Gamma_{\rm A}$ and $\Gamma_{\rm B}$ across the
  range $45 \leq \Gamma \leq 75$. In all cases,
    $L = 1.4\ell_{\rm B}$ and $H = 0.7 \ell_{\rm B}$. These profiles
  have been obtained by solving the Euler--Lagrange equation with
  Eqs. 10--12. Also shown in the Fig.~\ref{fig:lrValidation_junc} are
  results from molecular dynamics (MD) simulations, in which the cell
  dimensions are chosen such that the total number of particles is
  consistent with $\int_0^L\!\mathrm{d}z\,\rho(z)$ obtained from
  cDFT. In all cases, we observe excellent agreement between the
  neural cDFT + LMFT and MD. In Fig.~\ref{fig:lrValidation_vac}, we
  show results with $50.0 \le \Gamma_{\rm A} \le 87.5$ and
  $\Gamma_{\rm B}=0$, i.e., OCP--vacuum interfaces. Again, we observe
  excellent agreement between the cDFT and MD simulations. 

\section{Investigating the OCP capacitor}

\subsection{Equivalent circuit of the periodic system}

\begin{figure}[p]
  \centering
  \includegraphics[width=0.9\linewidth]{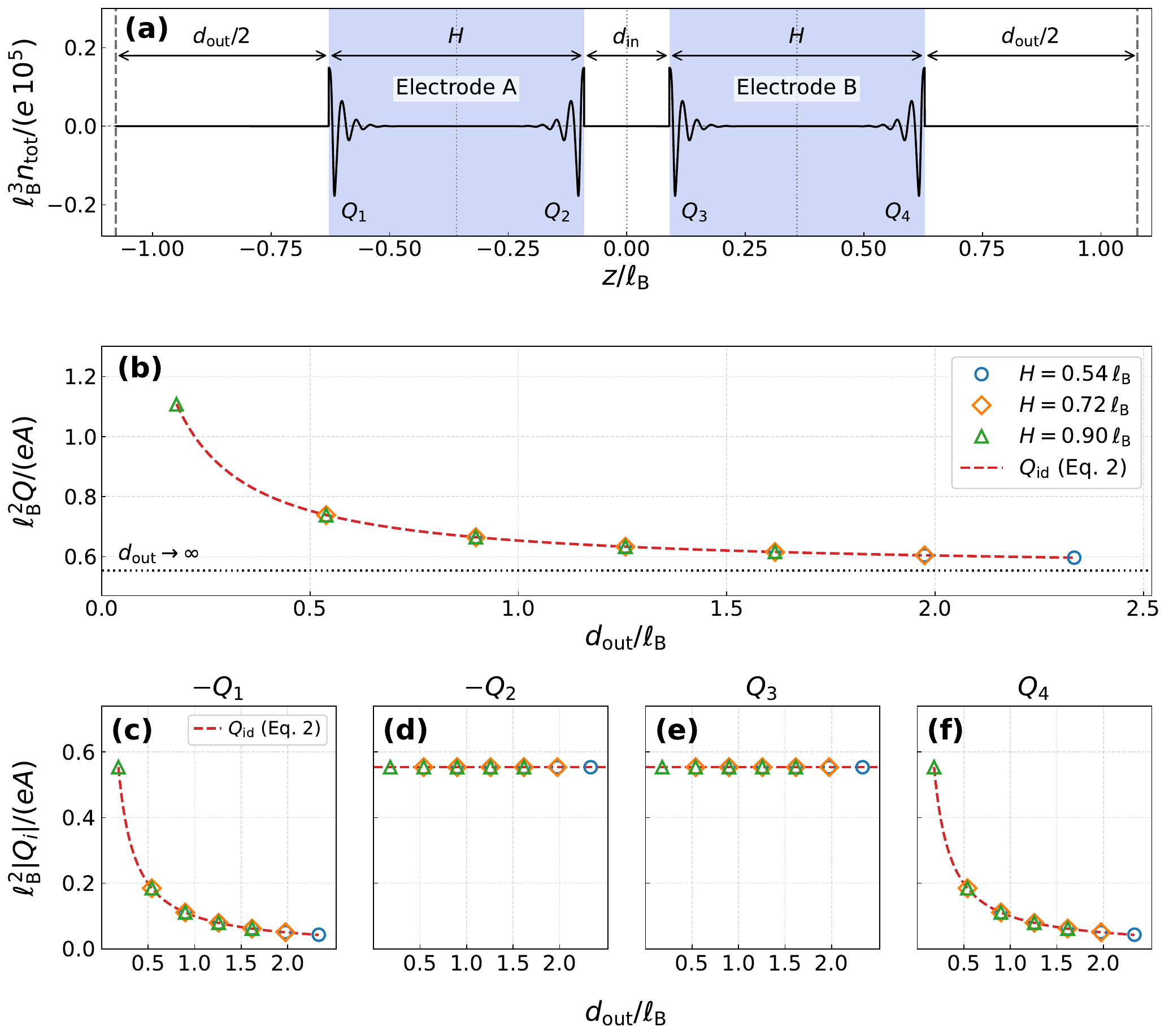}
  \caption{(a) Schematic of the two-electrode system under
      periodic boundary conditions. (b) The charge on one electrode
      ($Q$) vs vacuum gap for the ``outer'' capacitor, $d_{\rm
        out}$. $Q$ depends on $d_{\rm out}$ in a manner consistent
      with two ideal capacitors in parallel (Eq. 2). The result does
      not depend upon the thickness of the electrodes ($H$). (c-f)
      Measured charges for each interface. As $d_{\rm out}$ increases,
      the charge stored in the outer capacitor decreases [(c) and
      (f)], consistent with Eq.~2 in the main paper. The charge stored
      in the inner capacitor [(d) and (e)] is insensitive to the value
      of $d_{\rm out}$. All results are independent of $H$. In all
      cases, we have considered a system with
      $\Gamma_\mathrm{A} = \Gamma_\mathrm{B} = 50.0$,
      $d=0.18 \ell_\mathrm{B}$ and $e\beta\Psi = 5.0$.}
    \label{fig:width-indep}
\end{figure}

Under the periodic boundary conditions that we use, the cell comprises
two capacitors. As discussed in the main text, the appropriate
equivalent circuit description of our system is an infinite set of
capacitors connected in parallel, and the differential capacitance a
cell is
\begin{equation}
  C_{\rm diff} = C_{\rm diff}^{\rm (out)} + C_{\rm diff}^{\rm (in)},
\end{equation}
where $C_{\rm diff}^{\rm (out)}$ and $C_{\rm diff}^{\rm (in)}$ are the
individual capacitors that comprise the cell [see
Fig.~\ref{fig:width-indep}(a)]. In the main text, we only considered
cases in which each vacuum spacing had the same thickness,
$d_{\rm out} = d_{\rm in} = d$, such that
$C_{\rm diff}^{\rm (out)} = C_{\rm diff}^{\rm (in)}$. In
Fig.~\ref{fig:width-indep}(b), we show how $Q$ varies as we vary
$d_{\rm out}$ with $d_{\mathrm{in}} = 0.018\ell_{\rm B}$ held fixed. In all
cases, $\Gamma_{\rm A} = \Gamma_{\rm B} = 50$, and $H$ is the same for
both electrodes; result for different $H$ are, however, presented. Our
first observation is that no dependence on $H$ is observed. Second,
while we do observe a dependence on $d_{\rm out}$, this reflects the
behavior of the equivalent circuit model, i.e.,
\begin{equation}
  C_{\rm diff}/A = \frac{1}{4\pi d_{\rm out}} + \frac{1}{4\pi d_{\rm in}}.
\end{equation}
In Fig.~\ref{fig:width-indep}(c), we show how the charge at each
interface varies with $d_{\rm out}$, as indicated in
Fig.~\ref{fig:width-indep}(a), e.g.,
\[Q_3/A = \int_0^{(H+2)/2}\!\mathrm{d}z\,\left[n(z)+n_{\rm
    ext}(z)\right].\] Here, we observe that the charges associated with
the ``inner capacitor,'' $Q_2$ and $Q_3$ are independent of
$d_{\rm out}$, while the charges on the ``outer capacitor'' decrease
with $1/d_{\rm out}$. Again, we observe that results are independent
of $H$.

\begin{figure}[p]
  \centering
  \includegraphics[width=0.8\linewidth]{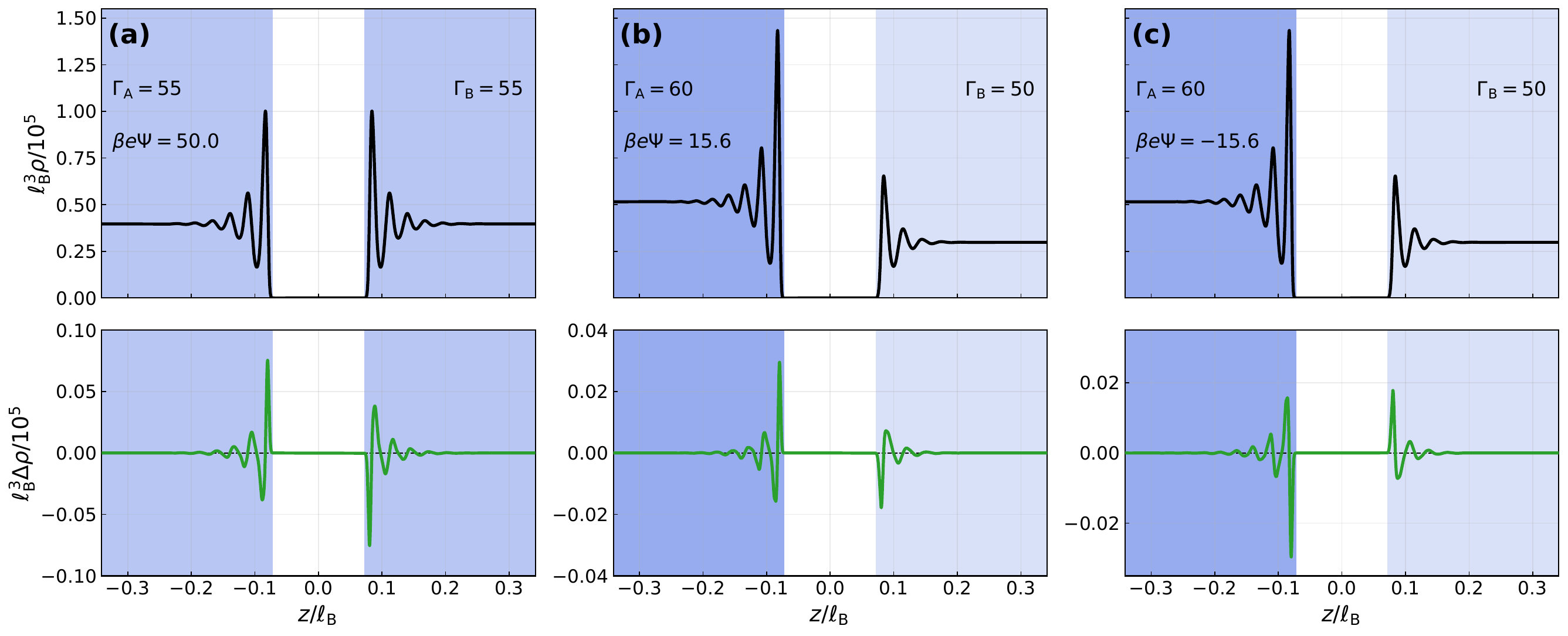}
  \caption{Top: Density profiles repeated from Fig.~4 in the main
      paper ($\Psi\neq 0$ only). Bottom: Corresponding density
      difference profiles, $\Delta\rho = \rho(z)-\rho_0(z)$, where
      $\rho_0$ is the density profile obtained at $\Psi = 0$.}
  \label{fig:capacitor-rho-diff}
\end{figure}

The fact that our results are independent of $H$, and that the
  inner capacitor is independent of $d_{\rm out}$ is a consequence
  that the OCP electrodes are sufficiently thick to completely screen
  any electric fields. For example, in
  Fig.~\ref{fig:capacitor-rho-diff}, we show that any charge induced
  by the bias $\Psi$ is localized to the interface.

\section{Additional results}

\begin{figure}[p]
  \centering
  \includegraphics[width=0.8\linewidth]{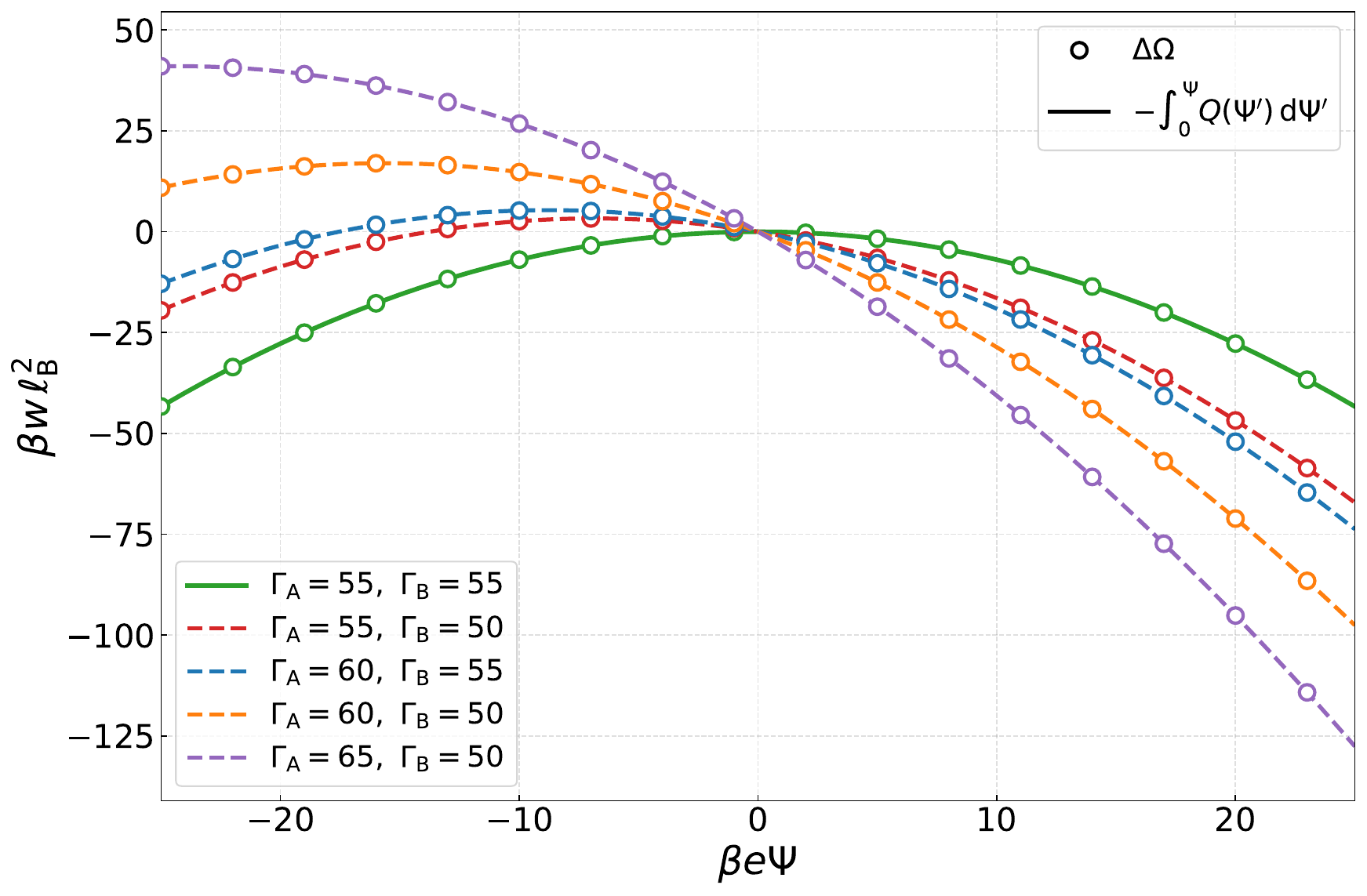}
  \caption{Reversible work $w(\Psi)$ for different combinations
      of $\Gamma_{\rm A}$ and $\Gamma_{\rm B}$, as indicated in the
      legend. As $|\Gamma_{\rm A}-\Gamma_{\rm B}|$ increases so too
      does $|\Psi_{\rm PZC}|$, the position of the maximum. }
  \label{fig:all_thermo}
\end{figure}

In Fig.~\ref{fig:all_thermo}, we present the reversible work
  $w(\Psi)$ to introduce a bias $\Psi$ for various combinations of
  $\Gamma_{\rm A}$ and $\Gamma_{\rm B}$ (see Fig. 5 in the main
  paper).

\bibliography{references}